\documentclass[10pt,a4paper]{extarticle}

\usepackage{style}

\title{Chirality-induced microwave nonreciprocity in a paramagnetic crystal at room temperature}

\author[1,2,3]{Qiuhong Luo}
\author[1,2,3]{Hao Wu\thanks{Corresponding author: hao.wu@bit.edu.cn}}
\author[2,3]{Dongfei Wang}
\author[1,2,3]{Qing Zhao}

\affil[1]{Center for Quantum Technology Research, School of Physics, Beijing Institute of Technology, Beijing 100081, China}
\affil[2]{Key Laboratory of Advanced Optoelectronic Quantum Architecture and Measurements (MOE), State Key Laboratory of Chips and Systems for Advanced Light Field Display, School of Physics, Beijing Institute of Technology, Beijing 100081, China}
\affil[3]{Beijing Key Laboratory of Quantum Matter State Control and Ultra-Precision Measurement Technology, School of Physics, Beijing Institute of Technology, Beijing 100081, China}

\date{}

\begin{document}

\maketitle
\vspace{-1em}

\noindent \textbf{Chiral cavity quantum electrodynamics (QED) provides a promising framework for nonreciprocal quantum control, directional information processing and sensing beyond reciprocal limits. However, in the microwave domain, realising these effects relies almost exclusively on dense ferrimagnets, due to the fundamental challenge of achieving chiral spin-photon coupling with sufficiently large cooperativity in other material platforms. Here we overcome the material constraints by exploiting a monolithic spin-photon coupling architecture and first uncover microwave chiral cavity QED in a paramagnetic crystal, ruby, at room temperature. We demonstrate that a chiral spin-photon interface emerges intrinsically in ruby, where the thermally polarised spins of dilute chromium ions asymmetrically couple to the polarisation-momentum-locked whispering-gallery modes supported by the sapphire host with near-unity magnetic filling. This configuration gives rise to a record spin-photon cooperativity of 20 for ruby spin systems, facilitating the observation of pronounced nonreciprocal microwave response. Leveraging the chiral cavity-QED effects, we realise a broadband optical pumping-free quantum magnetometer which is operational in Earth's field and exhibits a near 2-fold sensitivity enhancement offered by the nonreciprocity. Our work fills a critical materials gap, establishing dilute paramagnetic crystals as a room-temperature solid-state platform for investigating microwave chiral cavity QED and developing nonreciprocal quantum sensors. }

Chirality of cavity quantum electrodynamics (QED) is induced when light-matter interactions become asymmetrically dependent on the propagation direction of photons and the polarisation of dipole transitions\cite{Lodahl2017,Owens2022,SuarezForero2025}. This broken symmetry makes nonreciprocity an intrinsic property of the coupled system that has emerged as a route to beat the fundamental performance limits set in conventional reciprocal sensors\cite{Lau2018}. In the microwave domain, magnetic materials serve as a promising solid-state platform for exploring chiral cavity QED effects. Chiral coupling typically arises from the combination of polarisation-momentum locking in counter-propagating microwave modes and the circular-polarisation selectivity of spin transitions\,\mbox{\cite{Yu2020,Bourhill2023}}. Such chiral selectivity is switchable via magnetic bias fields due to magnetic gyrotropy of the materials\cite{Bourhill2023}. Despite the presence of chirality, achieving strong and exploitable nonreciprocity requires a large cooperativity of the spin-photon coupling\,\mbox{\cite{Zhang2020,GarciaPons2026}}, which imposes a stringent materials requirement that the polarisation, coherence and collectiveness of the spins need to be retained at large spin densities.

Ferrimagnetic materials comprising dense magnetically ordered electronic spins, e.g., yttrium iron garnet (YIG), have become the most popular platforms for investigating chiral microwave cavity QED effects at room temperature and have facilitated the development of both classical and quantum devices for nonreciprocal signal processing\cite{Wang2021,Qian2025,Zhang2020,Wang2024a}. However, achieving observable nonreciprocity with ferrimagnets typically requires a sizeable bias field ranging from tens to hundreds of millitesla (mT) to establish sufficient magnetisation, which increases system complexity and restricts device integration\cite{Kord2020}. Furthermore, dense dipolar interactions can introduce multiple magnetostatic modes\cite{Bourhill2023,Qian2025,Wu2025} and nonlinear spin dynamics\cite{Jin2026,Qu2025,Wu2026} that complicate the isolation of a single well-defined dipolar transition coupled asymmetrically to counter-propagating microwave photons, thereby smearing the nonreciprocal response. These constraints, together with the scarcity of material platforms beyond ferrimagnets, highlight a substantial materials gap that limits the translation of chiral cavity QED into portable, low-field nonreciprocal devices. Addressing this challenge calls for the exploration of new material platforms in the field of chiral cavity QED.

In addition to ferrimagnets, dilute paramagnetic materials can also exhibit gyrotropy under magnetic bias\cite{Benmessai2009,Goryachev2014}, while replacing dense magnetic order with spatially separated spin centres, such as vacancy defects, impurity ions or molecular dopants, whose dipolar interactions are much weaker. Representative dilute paramagnetic systems, such as nitrogen-vacancy (NV) centres in diamond and molecular spins of pentacene and its derivatives doped in \textit{p}-terphenyl crystals, have shown fruitful cavity QED effects at room temperature\cite{Oxborrow2012,Breeze2018,Breeze2017,Wu2021,Ng2023,Ng2021,Day2024,Wang2026a,Wang2026b}. Their zero-field-splitting (ZFS)-induced spin transitions are well defined and can be addressed without bias fields. Their strong coupling to microwave photons has enabled traceable calibration and enhanced sensitivity of linear quantum sensors, e.g., magnetometers\cite{Eisenach2021,Wu2022,Wang2024b,Han2026}, but at the expense of intense optical pumping -- watt-level average powers for continuous-wave operation and megawatt-level peak powers for pulsed operation -- to generate appreciable polarised spins, which degrades long-term device stability. This tradeoff arising from the intrinsically low spin density is further exacerbated by the far-from-unity magnetic filling factors of conventional discrete spin-cavity configurations. Moreover, to realise large spin-photon cooperativity in the above paramagnetic platforms, room-temperature demonstrations have so far  relied on one specific cavity-mode design, i.e., the $\mathrm{TE}_{01\delta}$ mode, which possesses a high Purcell factor\cite{Breeze2015} but does not support counter-propagating microwave photons with opposite local handedness and thus lacks chirality. As a result, room-temperature chiral cavity QED in dilute paramagnetic materials remains largely unexplored.

In this work, we demonstrate room-temperature chiral cavity QED in a dilute paramagnetic ruby crystal that simultaneously hosts a spin ensemble with a ZFS and the electromagnetic modes with a near-unity magnetic filling factor. Owing to the monolithic geometry, the thermally polarised spins of dilute chromium ions (\Cr) asymmetrically couple to the polarisation-momentum-locked whispering-gallery modes (WGMs) supported by the sapphire (\AlO{}) host with a high cooperativity, 
 revealing pronounced microwave nonreciprocity. Exploiting the nonreciprocity of the chiral spin-photon interface, we achieve sensitivity enhancement of a ruby magnetometer and demonstrate its capability, as an optical pumping-free quantum sensor, for broadband magnetic sensing of fast-moving targets with a wide dynamic range at ambient conditions. Our study lifts the material constraints for exploring microwave chiral cavity QED effects at room temperature and establishes a novel paradigm for nonreciprocal quantum sensing.

\begin{figure}[!t]
  \centering
  \includegraphics[width=1.0\linewidth]{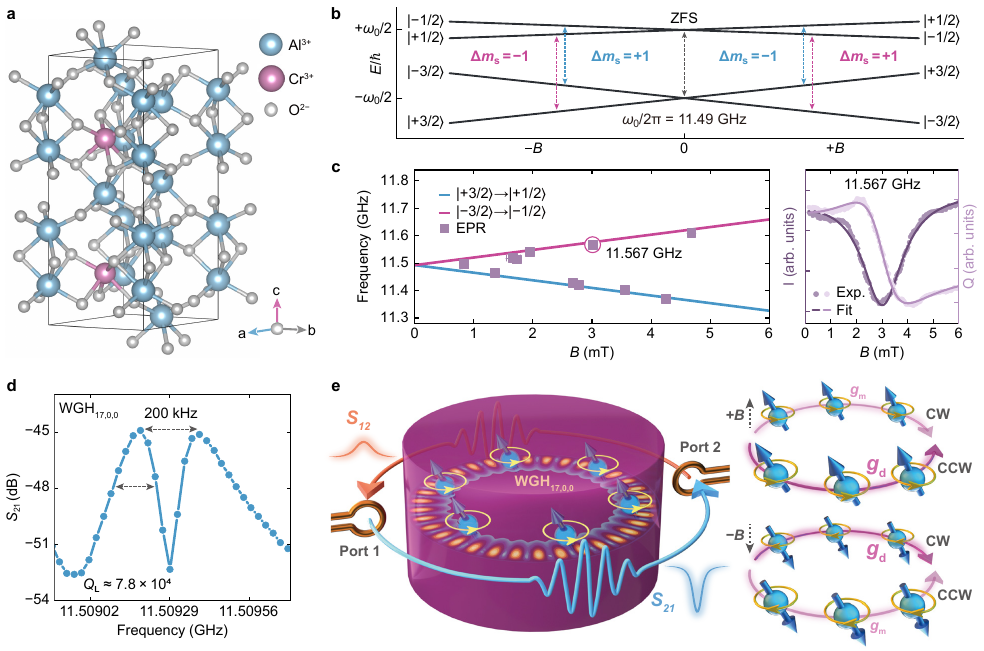}
  \caption{\textbf{Chiral spin-photon coupling in ruby at ambient conditions.}
  \textbf{a,} Crystal structure of ruby (\AlO:Cr$^{3+}$). Substitutional Cr$^{3+}$ ions provide paramagnetic spins in ruby.
  \textbf{b,} Ground-state spin levels of \Cr{} for a magnetic field along the crystal $c$ axis. The zero-field splitting (ZFS) is $11.49\,\mathrm{GHz}$. Purple and blue arrows mark the higher- and lower-frequency transitions, respectively.
  \textbf{c,} Left, NZF-EPR data (squares) and calculated transition frequencies (lines) of \mbox{\Cr{}} in ruby. Horizontal error bars denote standard errors from the fits and are smaller than the markers for most points.
  Right, in-phase ($I$) and quadrature ($Q$) signals measured at $11.567\,\mathrm{GHz}$.
  \textbf{d,} Transmission spectrum of the whispering-gallery mode (\WGH) supported by the ruby crystal at $B\approx5\,\mathrm{mT}$. Backscattering induces a mode doublet with a splitting $\Delta f=200\,\mathrm{kHz}$ and a loaded quality factor of $Q_{\mathrm{L}}\approx7.8\times10^4$.
  \textbf{e,} Schematic illustration of nonreciprocal microwave transmission due to chiral spin-photon coupling. Left, a Cr$^{3+}$ spin ensemble (blue spheres) couples to the \WGH{} mode (yellow field distribution), which is accessed through two loop antennas.
  Right, the clockwise (CW) and counterclockwise (CCW) travelling waves differ in their right- and left-circularly polarised magnetic-field fractions, yielding asymmetric coupling (\mbox{$g_{\mathrm{d}} > g_{\mathrm{m}}$}) to a given spin transition and hence nonreciprocal microwave transmission. Only the couplings to the higher-frequency transition are shown. }
  \label{fig:chiral-coupling}
\end{figure}

\section*{Spin and cavity characterisations of ruby}

Ruby forms when a small fraction of aluminium ions ($\mathrm{Al}^{3+}$) in sapphire are substituted by \Cr{} ions (Fig.~\ref{fig:chiral-coupling}a). A cylindrical single-crystal ruby with an elemental Cr concentration of \mbox{$0.15\,\mathrm{wt}\%$} is used in this study. The three unpaired $3d$ electrons of each \Cr{} ion form a localised paramagnetic spin centre. Without external magnetic fields, the crystalline electric field splits the ground-state spin manifold into the $\lvert m_{\mathrm{s}}=\pm 1/2\rangle$ and $\lvert m_{\mathrm{s}}=\pm 3/2\rangle$ doublets, whose frequency separation $\omega_0/2\pi$ is quantified by the ZFS parameter $2\lvert D\rvert/h\approx11.49\,\mathrm{GHz}$ \cite{Chang1978}. Applying a magnetic field along the crystal \mbox{$c$} axis lifts the degeneracy between the two spin transitions \mbox{$\lvert m_{\mathrm{s}}=-3/2\rangle\rightarrow\lvert m_{\mathrm{s}}=-1/2\rangle$} and \mbox{$\lvert m_{\mathrm{s}}=+3/2\rangle\rightarrow\lvert m_{\mathrm{s}}=+1/2\rangle$} with opposite changes in the spin projection quantum number (\mbox{$\Delta m_{\mathrm{s}}=+1$} and \mbox{$-1$}, respectively), whose frequencies interchange when the field polarity reverses (\mbox{Fig.~\ref{fig:chiral-coupling}b}). At room temperature, the populations in the ZFS states obey the Boltzmann distribution, which leads to a thermal polarisation of $P_{\mathrm{th}}\approx0.047\%$, corresponding to a polarised \Cr{} spin density $\rho_{\mathrm{pol}}$ of $3.3\times10^{16}\,\mathrm{cm}^{-3}$ for each transition (Supplementary Information, section 1).

To identify the spin transitions, we perform near-zero-field electron paramagnetic resonance (NZF-EPR) measurements (Fig.~\ref{fig:chiral-coupling}c). We define the laboratory $z$ axis to be parallel to the crystallographic $c$ axis of ruby. In this coordinate system, the ground-state spin Hamiltonian of \Cr{} under an external magnetic field $\bm{B}=(B_x,B_y,B_z)$ is
\begin{equation}
\mathcal{H}_{\mathrm{Cr^{3+}}}
=g_{\parallel}\mu_{\mathrm{B}}B_zS_z
+g_{\perp}\mu_{\mathrm{B}}(B_xS_x+B_yS_y)
+D\left[S_z^2-\frac{1}{3}S(S+1)\right].
\label{eq:spin-hamiltonian}
\end{equation}
Here, $S=3/2$ is the total electron spin quantum number of the \Cr{} spin, and $S_x$, $S_y$ and $S_z$ are the corresponding electron spin operators. $\mu_{\mathrm{B}}$ is the Bohr magneton. $g_{\parallel}$ and $g_{\perp}$ denote the axial and transverse $g$ factors, respectively, both of which are approximately 2\cite{SchulzDuBois1959}. As shown in Fig.~\ref{fig:chiral-coupling}c, by sweeping the external magnetic field applied along the ruby $c$ axis, two of the corresponding spin transitions $\lvert+3/2\rangle\rightarrow\lvert+1/2\rangle$ and $\lvert-3/2\rangle\rightarrow\lvert-1/2\rangle$ are measurable in the NZF-EPR spectroscopy when the spectrometer resonance is set at different frequencies (see Methods). According to the EPR line shapes, we extract a spin linewidth of $\kappa_{\mathrm{s}}/2\pi\approx56\,\mathrm{MHz}$ (Supplementary Information, section~2).

The low microwave loss of the sapphire host allows the ruby crystal itself to serve as a dielectric cavity that supports high-quality-factor (high-\textit{Q}) WGMs\cite{Hartnett2013,McNeilage2004}. In the microwave transmission spectrum ($S_{21}$) of the ruby measured under a bias field $B\approx5\,\mathrm{mT}$, an electromagnetic mode doublet close to the ZFS of \Cr{} spins appears at $\omega_{\mathrm{c}}/2\pi\approx11.509\,\mathrm{GHz}$, with a splitting of \mbox{$200\,\mathrm{kHz}$} and a loaded quality factor of \mbox{$Q_{\mathrm{L}}\approx7.8\times10^4$} (Fig.~\ref{fig:chiral-coupling}d). The bias field was applied to decouple the absorptive spins from interacting with the mode, avoiding the $Q$-spoiling effect\cite{Chang1978,Schuster2010}. The observed mode is consistent with the simulated \WGH{} mode, which is a 17th-order WGM with a predominantly radial microwave magnetic field (Fig.~\ref{fig:chiral-coupling}e) and a magnetic filling factor of \mbox{$\zeta=0.92$}. The mode assignment is further confirmed by matching an additional observed WGM family with the simulations (Supplementary Information, section 3).
In the absence of backscattering and spin-photon coupling, the \WGH{} resonance consists of two degenerate travelling-wave modes propagating in the clockwise (CW) and counterclockwise (CCW) directions. The $200$-kHz splitting arises primarily from backscattering between these modes due to imperfections in the cavity geometry and probe-induced perturbations\cite{Benmessai2009,Goryachev2014}. The finite-element simulation shows that the CW and CCW modes each have right- and left-circularly polarised (RCP and LCP) magnetic-field components, with integrated RCP/LCP fractions of $45\%$/$55\%$ for CW and $55\%$/$45\%$ for CCW (Supplementary Information, section 3).

Fig.~\ref{fig:chiral-coupling}e illustrates the monolithic architecture supporting the chiral spin-photon coupling in the ruby crystal.
According to the transition selection rules\mbox{\cite{Chang1978,SchulzDuBois1959}}, the $\lvert-3/2\rangle\rightarrow\lvert-1/2\rangle$ (\mbox{$\Delta m_{\mathrm{s}}=+1$}) transition couples to the RCP fields of both the CW and CCW modes. Their unequal RCP fractions lead to a dominant coupling to the CCW mode with strength \mbox{$g_{\mathrm{d}}$} and a minor coupling to the CW mode with strength \mbox{$g_{\mathrm{m}}$}. The $\Delta m_{\mathrm{s}}=-1$ transition couples to the LCP fields of the CW and CCW modes with strengths \mbox{$g_{\mathrm{d}}$} and \mbox{$g_{\mathrm{m}}$}, respectively. Such asymmetrical spin-photon couplings lay the foundation of the nonreciprocal microwave transmission behaviours\cite{Qian2025}. Reversing the magnetic field interchanges the frequencies of the two spin transitions (Supplementary Information, section~2), thereby reversing the transmission asymmetry.

\section*{Chiral cavity-QED-induced microwave nonreciprocity }

\begin{figure}[!t]
  \centering
  \includegraphics[width=1.0\linewidth]{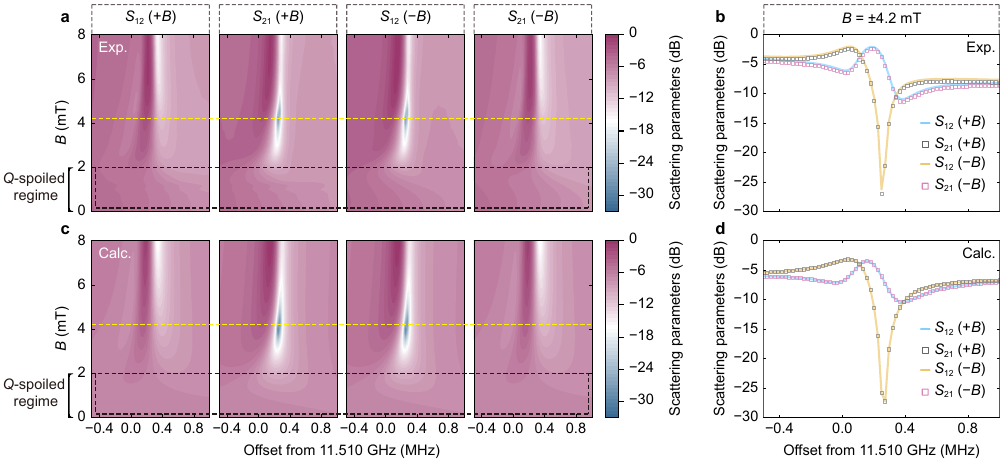}
  \caption{\textbf{Microwave characterisation of the chiral spin-photon coupling in ruby.}
  \textbf{a,} Experimental transmission spectra. Scattering parameters $S_{12}(+B)$, $S_{21}(+B)$, $S_{12}(-B)$ and $S_{21}(-B)$, plotted as two-dimensional maps versus magnetic fields and frequency offsets.
  \textbf{b,} Transmission spectra at \mbox{$B=\pm4.2\,\mathrm{mT}$}, extracted from the maps in \textbf{a} along the yellow dashed lines.
  \textbf{c,d,} Corresponding simulated transmission spectra and cross-sectional profiles, respectively. Both experimental and simulated spectra show nonreciprocal transmission, $S_{12}(+B)\neq S_{21}(+B)$ and $S_{12}(-B)\neq S_{21}(-B)$, as well as the field-reversal symmetry \mbox{$S_{21}(\omega,\pm B)=S_{12}(\omega,\mp B)$}.
  The black dashed boxes in \textbf{a} and \textbf{c} indicate the $Q$-spoiled regime, where the modes become invisible at low fields due to strong spin absorption. For display, the experimental (\mbox{\textbf{a,b}}) and simulated (\mbox{\textbf{c,d}}) spectra are each normalised with the global maximum set to \mbox{$0\,\mathrm{dB}$}. }
  \label{fig:nonreciprocal-transmission}
\end{figure}

We first validate the presence of chiral cavity-QED effects by measuring the microwave transmission properties of the ruby. Fig.~\ref{fig:nonreciprocal-transmission}a shows the measured field-dependent scattering parameters of the \WGH{} mode with opposite magnetic-field polarities ($+B$ and $-B$) for both transmission directions. Below $\sim2\,\mathrm{mT}$, the mode resonance is unresolved in all four configurations, $S_{12}(+B)$, $S_{21}(+B)$, $S_{12}(-B)$ and $S_{21}(-B)$. This corresponds to a $Q$-spoiled regime, where both \Cr{} spin transitions contribute to microwave absorption near the \WGH{} resonance and the $Q$-factor is significantly reduced\cite{Schuster2010}. This is one of the signatures revealing the non-trivial spin-photon coupling in ruby.

When the magnetic field is increased beyond the $Q$-spoiled regime, the resonance becomes visible in all four transmission spectra and exhibits Fano line shapes. Under $+B$, the resonance at $\omega_{\mathrm{c}}/2\pi\approx11.510\,\mathrm{GHz}$ manifests as a peak for $S_{12}$, whereas for $S_{21}$, a sharp resonant dip appears, demonstrating nonreciprocal microwave transmission. Such nonreciprocity provides direct evidence that the \Cr{} spin ensemble asymmetrically couples to counter-propagating microwave photons, consistent with established magnon-based chiral cavity-QED systems\cite{Zhang2020,Wang2021}. The isolation reaches $23.6\,\mathrm{dB}$ at $B=+4.2\,\mathrm{mT}$ (Fig.~\ref{fig:nonreciprocal-transmission}b). Interestingly, when the magnetic-field polarity is switched from $+B$ to $-B$, the isolation direction is completely reversed, giving rise to a field-reversal symmetry $S_{21}(\omega,\pm B)=S_{12}(\omega,\mp B)$. This field-controlled interchange of the isolation direction further consolidates the chiral spin-photon coupling underlying the nonreciprocity.

 As shown in Fig.~\ref{fig:nonreciprocal-transmission}c,d, those observations are well reproduced by the simulation based on an input--output model detailed in Methods. In the model, the CW and CCW \WGH{} modes couple chirally to both \Cr{} spin transitions and are also mixed due to the backscattering\cite{Bourhill2023,Benmessai2009,Goryachev2014}.
The simulated RCP and LCP fractions determine the coupling ratio $g_{\mathrm{d}}/g_{\mathrm{m}}\approx1.1$. Fitting the measured transmission spectra in Fig.~\ref{fig:nonreciprocal-transmission}a with this constraint yields $g_{\mathrm{d}}/2\pi=\text{4.8}\,\mathrm{MHz}$ and $g_{\mathrm{m}}/2\pi=\text{4.3}\,\mathrm{MHz}$ (Methods). Together with $\kappa_{\mathrm{s}}/2\pi=\text{56}\,\mathrm{MHz}$ and the loaded cavity linewidth $\kappa_{\mathrm{c}}/2\pi=$\,\mbox{$147$}$\,\mathrm{kHz}$, the chiral spin-photon coupling can be further quantified using the handedness-dependent cooperativities of $C_{\mathrm{d}}=4g_{\mathrm{d}}^2/(\kappa_{\mathrm{s}}\kappa_{\mathrm{c}})=11$ and $C_{\mathrm{m}}=4g_{\mathrm{m}}^2/(\kappa_{\mathrm{s}}\kappa_{\mathrm{c}})=9$. For either transition, the total cooperativity, $C_{\mathrm{fit}}=C_{\mathrm{d}}+C_{\mathrm{m}}=20$, is comparable to the theoretical prediction via $C_{\mathrm{th}}=\gamma_{\mathrm{e}}^2 n_{\perp}^2\hbar\mu_0\rho_{\mathrm{pol}}Q_{\mathrm{L}}\zeta/\kappa_{\mathrm{s}}\approx27$ (Supplementary Information, section 5), where \mbox{$\gamma_{\mathrm{e}}$} is the electron gyromagnetic ratio, \mbox{$\hbar$} is the reduced Planck constant, $\mu_0$ is the vacuum permeability, and $n_{\perp}=1$ is the transverse-field geometric factor.

Table~\ref{tab:platform-comparison} compares the spin-photon-coupling parameters reported from the representative solid-state microwave cavity-QED platforms at room temperature. Although the present ruby system has the broadest spin linewidth among the listed platforms, the monolithic architecture embedding the thermally polarised spins in the WGM cavity offers it the highest quality factor and magnetic filling factor. Therefore, compared with the paramagnetic platforms, its total cooperativity of 20 is approximately twice that of the optically pumped NV centres in diamond\cite{Breeze2018} and about 11 times that of the \Cr{} spin ensemble coupled to the $\mathrm{TE}_{01\delta}$ electromagnetic mode in ruby\cite{Wilcox2022}. The photoexcited pentacene triplet spins in a \textit{p}-terphenyl crystal (PC:PTP) platform can reach a much larger cooperativity of approximately $190$, which is so far the state-of-the-art for the room-temperature paramagnetic spin systems, but such a strong-coupling condition cannot be sustained continuously\cite{Breeze2017}. We note that none of the reported dilute paramagnetic platforms have shown chiral cavity-QED effects or nonreciprocal microwave response. The ferrimagnetic YIG platform is the model system enabling the microwave nonreciprocity owing to the substantial cooperativity up to $795$, but requires a bias field of approximately $235\,\mathrm{mT}$\cite{Gardin2024}. In comparison, the present ruby system shows continuous-wave nonreciprocal microwave transmission at only $2.6\,\mathrm{mT}$. On the other hand, although the coupling contrast of the monolithic ruby system $g_{\mathrm{d}}/g_{\mathrm{m}}\approx\text{1.1}$ is smaller than that in the cavity-magnonic systems where the coupling of magnons to one of the two counter-propagating cavity modes can vanish at special positions in the chiral microwave field, it is sufficient to produce pronounced nonreciprocity in microwave transmission with the isolation performance comparable to the YIG-based cavity-magnonic systems\cite{Bourhill2023,Qian2025}.

\begin{table}[!htbp]
  \centering
  \caption{\textbf{Comparison of the representative room-temperature solid-state microwave cavity-QED platforms.}
  $\kappa_{\mathrm{s}}/2\pi$, $Q_{\mathrm{L}}$, $\zeta$, $C$ and $B_0$ denote the spin linewidth, loaded cavity quality factor, magnetic filling factor, cooperativity and operating bias magnetic field, respectively. For NV centres in diamond\cite{Breeze2018}, the reported magnetic filling factor of 0.14 was calculated using the central hole of the sapphire resonator. For PC:PTP\cite{Breeze2017}, $\zeta\approx0.11$ is estimated from the pumped sample and magnetic mode volumes. For YIG\cite{Gardin2024}, the listed values of $\kappa_{\mathrm{s}}/2\pi$, $Q_{\mathrm{L}}$, $C$ and $B_0$ correspond to the $6.594\,\mathrm{GHz}$ cavity mode, while $\zeta\leq0.16$ denotes the maximum filling factor reported in that work. }
  \label{tab:platform-comparison}
  \setlength{\tabcolsep}{3.2pt}
  \renewcommand{\arraystretch}{1.25}
  \resizebox{\textwidth}{!}{%
  \begin{tabular}{lcccccccc}
    \hline
    Materials & $\kappa_{\mathrm{s}}/2\pi$ (MHz) & $Q_{\mathrm{L}}$ & $\zeta$ & Cavity mode & $C$ & $B_0$ (mT) & Operating scheme & System reciprocity \\
    \hline
    NV\cite{Breeze2018} & 0.62 & 30{,}000 & 0.14 & $\mathrm{TE}_{01\delta}$ & 10.6 & $\sim430$ & Continuous-wave & Reciprocal \\
    Ruby\cite{Wilcox2022} & 42 & 17{,}000 & 0.69 & $\mathrm{TE}_{01\delta}$ & 1.8 & 3.1 & Continuous-wave & Reciprocal \\
    PC:PTP\cite{Breeze2017} & 0.11 & 8{,}500 & $\sim0.11$ & $\mathrm{TE}_{01\delta}$ & $\sim190$ & 0 & Pulsed & Reciprocal \\
    YIG\cite{Gardin2024} & 5 & 388 & $\leq0.16$ & Reentrant & $\sim795$ & $\sim235$ & Continuous-wave & Nonreciprocal \\
    Ruby (this work) & 56 & 78{,}000 & 0.92 & $\mathrm{WGH}_{17,0,0}$ & 20 & 2.6 & Continuous-wave & Nonreciprocal \\
    \hline
  \end{tabular}%
  }
\end{table}

\begin{figure}[!t]
  \centering
  \includegraphics[width=1.0\linewidth]{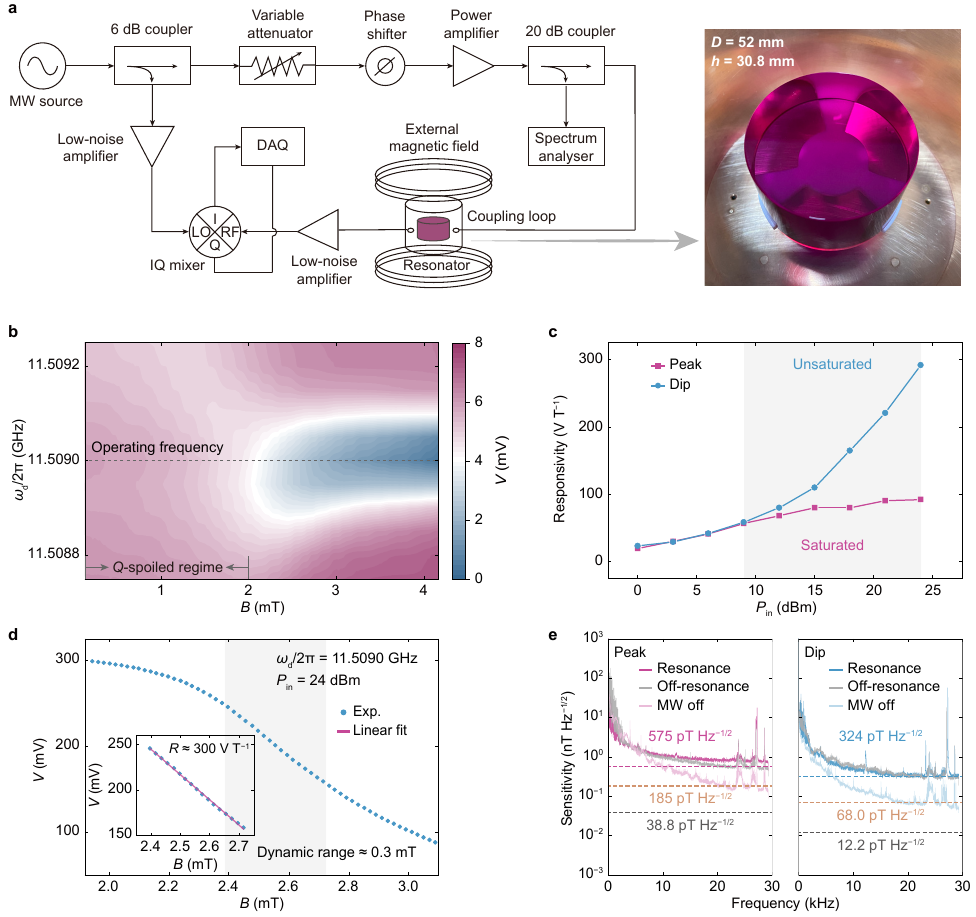}
  \caption{\textbf{Nonreciprocal ruby magnetometry enabled by chiral cavity QED.}
  \textbf{a,} Experimental setup and microwave signal chain. The arrow indicates the ruby used in this work.
  \textbf{b,} Two-dimensional map of the dip-configuration output voltage versus magnetic field and driving frequency. The optimal operating frequency of $11.5090\,\mathrm{GHz}$ (grey dashed line) and bias field of $B_0\approx2.6\,\mathrm{mT}$ place the dip configuration in its linear and high-slope response region. The arrow marks the $Q$-spoiled regime.
  \textbf{c,} Dependence of the responsivity on the input microwave power for the nonreciprocal configurations.
  \textbf{d,} Determination of the linear dynamic range of the ruby magnetometer operating with the dip configuration at the optimal conditions. The inset shows a linear fit with a responsivity of approximately $300\,\mathrm{V}\,\mathrm{T}^{-1}$.
  \textbf{e,} Sensitivity comparison between the nonreciprocal configurations of the ruby magnetometer. Within the $20$--$29.3\,\mathrm{kHz}$ low-noise band, the projected sensitivities are $575\,\text{\mbox{$\mathrm{pT}\,\mathrm{Hz}^{-1/2}$}}$ for the peak configuration (pink dashed line) and $324\,\text{\mbox{$\mathrm{pT}\,\mathrm{Hz}^{-1/2}$}}$ for the dip configuration (blue dashed line). The orange dashed lines indicate the projected electronic-noise-limited sensitivities of $185\,\text{\mbox{$\mathrm{pT}\,\mathrm{Hz}^{-1/2}$}}$ and $68.0\,\text{\mbox{$\mathrm{pT}\,\mathrm{Hz}^{-1/2}$}}$ for the peak and dip configurations, respectively. The grey dashed lines indicate the calculated Johnson--Nyquist-noise-limited sensitivities of $\text{38.8}\,\text{\mbox{$\mathrm{pT}\,\mathrm{Hz}^{-1/2}$}}$ and $\text{12.2}\,\text{\mbox{$\mathrm{pT}\,\mathrm{Hz}^{-1/2}$}}$ for the peak and dip configurations, respectively.}
  \label{fig:magnetometry}
\end{figure}

\section*{ Nonreciprocal ruby magnetometer}

Nonreciprocity has been proposed as a route to enhance sensing performance, but experimental demonstrations remain limited and have so far mainly relied on non-Hermitian systems\cite{Lau2018}. We therefore use the chiral cavity-QED response established in the ruby system to demonstrate nonreciprocal magnetic-field sensing at room temperature. Because the \Cr{} ensemble is thermally polarised at room temperature, it enables an optics-free cavity-enhanced quantum magnetometer readout scheme\,\mbox{\cite{Wilcox2022}}, in which magnetic-field variations shift the \Cr{} spin-transition frequencies and thereby modify the chiral transmission response of the \WGH{} mode interrogated by a microwave drive. The transmitted microwave signals are down-converted into baseband voltage as the magnetometer output using a homodyne readout chain (Fig.~\ref{fig:magnetometry}a).

The nonreciprocal transmission configurations (peak and dip shown in Fig.~\ref{fig:nonreciprocal-transmission}) established by the chiral cavity-QED effects are evaluated and compared in terms of the magnetic-field response. For each configuration, the operating frequency and bias field are first determined from a two-dimensional map of the magnetometer output as a function of magnetic field and driving frequency. Figure~\ref{fig:magnetometry}b shows the corresponding map for the dip configuration, where the optimal driving frequency of $11.5090\,\mathrm{GHz}$ and bias field of $B_0\approx2.6\,\mathrm{mT}$ provide the highest slope of the field-to-voltage correlation, i.e., the responsivity\cite{Han2026}. The peak configuration is optimised in the same way (Supplementary Information, section 6).

At the optimal operating frequency of each configuration, the power dependence of the responsivity is measured to optimise the input microwave power $P_{\mathrm{in}}$ (Fig.~\ref{fig:magnetometry}c). As $P_{\mathrm{in}}$ increases from $0$ to $24\,\mathrm{dBm}$, the responsivity rises from $23$ to $292\,\mathrm{V}\,\mathrm{T}^{-1}$ for the dip configuration, versus only $20$ to $92\,\mathrm{V}\,\mathrm{T}^{-1}$ for the peak configuration. This reveals more than 3-fold responsivity enhancement offered by the dip configuration compared to the conventional peak configuration widely used in cavity-enhanced classical and quantum sensing scenarios\cite{6423197,PhysRevD.109.095037}. Below $9\,\mathrm{dBm}$, the two configurations exhibit nearly identical power-dependent responsivity. When the power is increased above $9\,\mathrm{dBm}$, the responsivity increase in the peak configuration gradually approaches saturation, whereas that in the dip configuration continues to rise even in a steeper manner and shows no sign of saturation up to $24\,\mathrm{dBm}$. Since the higher driving power not only increases the responsivity but also the noise, by taking the output-voltage noise amplitude spectral density into account (Supplementary Information, section 6), the optimal driving power was determined to be $P_{\mathrm{in}}=24\,\mathrm{dBm}$ for both configurations. Under these optimal conditions, the dip configuration achieves a wide linear dynamic range of about $0.3\,\mathrm{mT}$ with a responsivity of approximately $300\,\mathrm{V}\,\mathrm{T}^{-1}$ (\mbox{Fig.~\ref{fig:magnetometry}d}).

The calibrated responsivities of the two configurations were then combined with their measured noise amplitude spectral densities to determine the corresponding sensitivities (Fig.~\ref{fig:magnetometry}e). Within the $20$--$\text{29.3}\,\mathrm{kHz}$ band, the projected optimal sensitivities are $575\,\text{\mbox{$\mathrm{pT}\,\mathrm{Hz}^{-1/2}$}}$ and $324\,\text{\mbox{$\mathrm{pT}\,\mathrm{Hz}^{-1/2}$}}$ for the peak and dip configurations, respectively. The $1.8$-fold sensitivity improvement indicates the advantage of the dip configuration for the magnetometer readout. Remarkably, owing to the chiral cavity-QED-induced nonreciprocity, this performance enhancement can be readily achieved by converting the transmission configuration via reversing either the transmission direction or the bias-field polarity. We also notice that, with the microwave drive turned off, the measured noise floor set by the amplifier and digitiser electronics is substantially lowered, indicating the readout-electronics-limited sensitivities of $185\,\text{\mbox{$\mathrm{pT}\,\mathrm{Hz}^{-1/2}$}}$ and $68.0\,\text{\mbox{$\mathrm{pT}\,\mathrm{Hz}^{-1/2}$}}$ for the peak and dip configurations, respectively. This echoes the previous studies which have shown that for the microwave-readout-based magnetometers, the phase noise of the microwave source is a key factor limiting the sensitivity\cite{Berzins2024,barry2023ferrimagnetic}. On this basis, we envision that further optimisation of the microwave sources and readout electronics could allow the sensitivities of the peak and dip configurations to approach the room-temperature Johnson--Nyquist-noise limits of $\text{38.8}\,\text{\mbox{$\mathrm{pT}\,\mathrm{Hz}^{-1/2}$}}$ and $\text{12.2}\,\text{\mbox{$\mathrm{pT}\,\mathrm{Hz}^{-1/2}$}}$, respectively (Supplementary Information, section 7).

\section*{Broadband magnetic sensing of moving targets in Earth's field }

\begin{figure}[!t]
  \centering
  \includegraphics[width=1.0\linewidth]{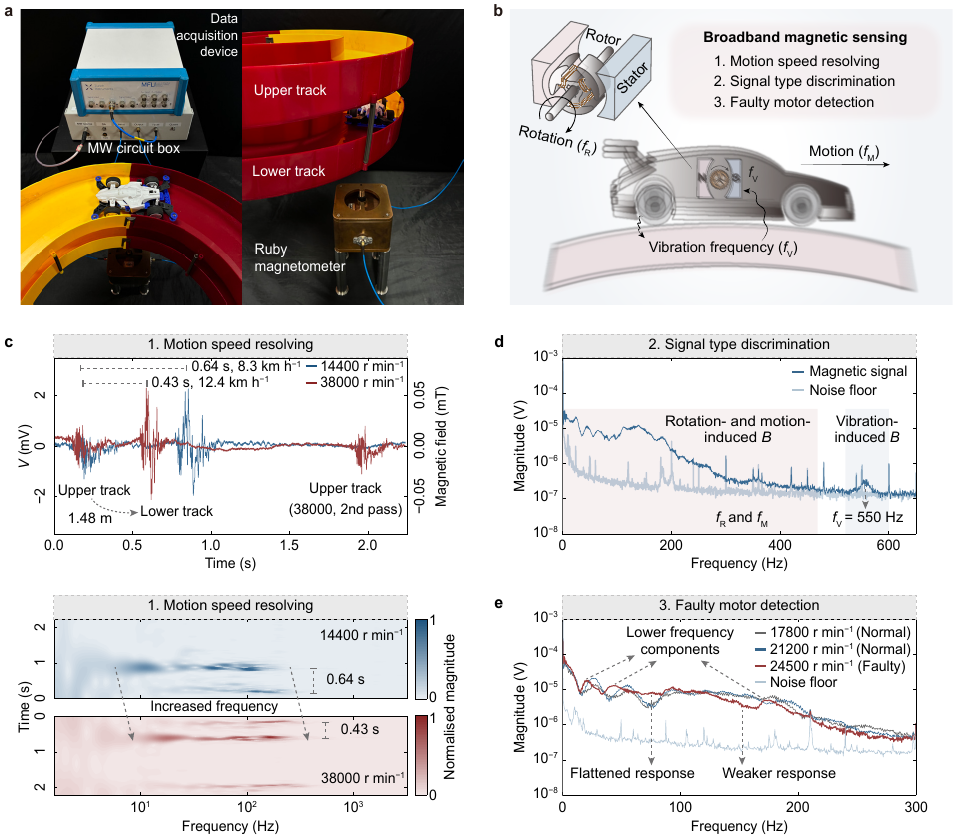}
  \caption{\textbf{Earth-field magnetic sensing of moving targets using the ruby magnetometer.}
  \textbf{a,} Experimental setup. The ruby magnetometer is placed beneath a dual-layer plastic track to monitor a moving mini 4WD in real time.
  \textbf{b,} Schematic of the sensing mechanism. The magnetic signals $f_{\mathrm{M}}$ and $f_{\mathrm{R}}$ arise from the motion and rotation of the motor, while the signal with an intrinsic frequency $f_{\mathrm{V}}$ originates from the track-vibration-induced magnetic field.
  \textbf{c,} Upper: time-domain magnetic signals from the target operated with the rotor speeds of the motor at $14{,}400\,\mathrm{r}\,\mathrm{min}^{-1}$ and $38{,}000\,\mathrm{r}\,\mathrm{min}^{-1}$. Lower: wavelet transforms of the corresponding signals, showing the frequency distribution as a function of time.
  \textbf{d,} Frequency-domain comparison between the magnetic signal and the noise floor. The noise floor is measured with the target stationary on the track.
  \textbf{e,} Comparison among the frequency-domain magnetic signals obtained from the normal and faulty motors. }
  \label{fig:moving-target}
\end{figure}

For practical applications, it is desirable for quantum magnetometers to operate in unshielded or bias-field-free (i.e., terrestrial) environments\cite{Oelsner2022,Marmugi2017}. We demonstrate the feasibility of the nonreciprocal ruby magnetometer for achieving this goal by broadband sensing of multi-origin magnetic fields from a moving target, e.g., a mini four-wheel-drive vehicle (mini 4WD), as shown in Fig.~\ref{fig:moving-target}a. The sensing mechanism is illustrated in Fig.~\ref{fig:moving-target}b. The rotor and stator of the motor in the mini 4WD can generate the magnetic fields associated with the rotating and motion speeds, whose characteristic frequency components are denoted by $f_{\mathrm{R}}$ and $f_{\mathrm{M}}$, respectively. In addition, the target motion can induce vibrations of the track at a characteristic frequency $f_{\mathrm{V}}$. This vibration can be transferred back to the motor producing a magnetic-field component at the same frequency. Therefore, by distinguishing the distinct magnetic-field components, the magnetometer would enable motion-speed resolving, signal-type discrimination and faulty-motor detection of the moving target.

Fig.~\ref{fig:moving-target}c shows the zero-bias time-resolved magnetic responses of the ruby magnetometer for the target driven by motors with rotor speeds of $14{,}400\,\mathrm{r}\,\mathrm{min}^{-1}$ and $38{,}000\,\mathrm{r}\,\mathrm{min}^{-1}$. The magnetic origin of the signals has been verified by calibrating the magnetometer under resonant and off-resonance conditions (Supplementary Information, section 8) which rules out the contributions from the non-magnetic signal leakage. Within a $\sim2.2$-s sensing time window, both motors produce sequences of fast-varying magnetic signals with different time intervals, arising from the two-layer structure of the track and the distinct motion speeds. The relatively strong signals with the peak amplitude of 2 mV, corresponding to an instantaneous field strength of 0.05 mT, appear when the target passes by the magnetometer through the lower track where the sensor--target distance is the minimum. The peak amplitude is roughly halved when the target moves on the upper track. For rotor speeds of $14{,}400\,\mathrm{r}\,\mathrm{min}^{-1}$ and $38{,}000\,\mathrm{r}\,\mathrm{min}^{-1}$, the time intervals between the upper- and lower-track peaks (separated by a \mbox{$1.48$}-m travel distance) are $0.64$\mbox{$\,\mathrm{s}$} and $0.43\,\mathrm{s}$, corresponding to motion speeds of $8.3\,\mathrm{km}\,\mathrm{h}^{-1}$ and $12.4\,\mathrm{km}\,\mathrm{h}^{-1}$, respectively. For the faster motor, an additional signal appears near $2\,\mathrm{s}$ as the target passes the upper track a second time within the same window. Moreover, the wavelet transformation of the signals indicates that, owing to the broadband response of the magnetometer, the rotor speeds can also be resolved, of which the dominant frequency components spanning over two orders of magnitude shift clearly towards the higher band for the faster rotor.

The ability of the magnetometer to distinguish different types of magnetic signals from the target is demonstrated in Fig.~\ref{fig:moving-target}d. We have compared the frequency components below 600 Hz of the signals detected from the moving and stationary target on the track. Within the frequency range, the magnetic signals obtained from the moving target lift up the noise floor set by the stationary target, especially from DC to 500 Hz, where a broad spectral envelope with a peak feature centred near $140\,\mathrm{Hz}$ is evident. Such a broadband response is consistent with the continuous variation in the sensor--target distance during target motion and can be attributed to magnetic-field contributions from both the rotor and the stator. In addition, a signal near $550\,\mathrm{Hz}$ is also obtained from the moving target while absent under the stationary condition, whose frequency remains unchanged for the moving targets with different motors (Supplementary Information, section 8). This indicates that the origin of the approximately 550-Hz signal is irrelevant to the rotation- and motion-induced fields generated by the rotor or stator\nolinebreak. Instead, it is likely to be caused by the backaction of the track vibration to the magnetic target whose frequency ties to the intrinsic property of the track.

Finally, we show in Fig.~\ref{fig:moving-target}e that the magnetometer can also be employed to identify the magnetic signatures of the hidden motor faults when the target is moving. The normal motors with rotor speeds of $17{,}800\,\mathrm{r}\,\mathrm{min}^{-1}$ and $21{,}200\,\mathrm{r}\,\mathrm{min}^{-1}$ show similar spectral configurations, whose oscillating peaks below 100 Hz almost overlap, while the feature near $180\,\mathrm{Hz}$ blueshifts for the faster motor, consistent with the rotor-speed-dependent frequency shift observed in Fig.~\ref{fig:moving-target}c. In contrast, despite its higher rotor speed of $24{,}500\,\mathrm{r}\,\mathrm{min}^{-1}$, the faulty motor anomalously shows overall lower-frequency components compared to the normal motors with lower rotor speeds. Besides, near $75\,\mathrm{Hz}$, the normal motors exhibit a pronounced local minimum, while it is absent for the faulty motor and the spectrum is nearly flat at this specific frequency. Around $160\,\mathrm{Hz}$, where the normal-motor spectra exhibit a clear response, the faulty-motor spectrum shows a markedly weaker feature. These results reveal that the broadband magnetometer can help diagnose the early-stage defects in operating motors in a contactless and non-destructive manner.

\section*{Discussion}

By exploiting the monolithic architecture of a ruby crystal, we have first demonstrated microwave chiral cavity QED in a paramagnetic system at room temperature. This architecture supports the asymmetrical coupling between the gyrotropic spin ensemble and polarisation-momentum locked WGMs in a single material platform. Despite the dilute paramagnetic spin density and small thermal polarisation, the high loaded quality factor and near-unity magnetic filling factor of the WGMs can still bring the asymmetrical spin-photon coupling into the high-cooperativity regime with a cooperativity of 20, allowing a moderate chiral coupling contrast to generate a pronounced microwave nonreciprocity.

 Furthermore, we have shown that employing the nonreciprocity-induced transmission dip for the ruby magnetometer can improve the sensitivity by a factor of $1.8$ to $324\,\text{\mbox{$\mathrm{pT}\,\mathrm{Hz}^{-1/2}$}}$ compared to the conventional peak configuration. More importantly, due to the chiral cavity QED effects, the configuration conversion from the peak to dip can be easily achieved by either exchanging the input and output or reversing the bias field.
The ruby magnetometer developed here shows the advantages of the broadband response (tens of kHz), wide dynamic range ($0.3\,\mathrm{mT}$) and optics-free configuration, which can be useful for the application scenarios requiring robust integrable magnetometers with moderate sensitivities. We demonstrate this potential by applying the magnetometer for detecting a magnetic moving target with an average speed of 10 km h$^{-1}$ in Earth's field, which reveals its promising functions in motion-speed resolving, signal-type discrimination and non-contact diagnosis of faulty motors.

By extending the microwave chiral cavity QED from cavity magnonics\cite{Zhang2020,Wang2021,Bourhill2023,Gardin2024} to a dilute paramagnetic ensemble, this work shows that perfect magnetic ordering and complete chiral selectivity are not prerequisites for observable nonreciprocity when the collective spin-photon cooperativity is sufficiently high. Looking forward, increasing the local microwave helicity\cite{Bourhill2023}, suppressing CW--CCW backscattering\cite{Svela2020} and reducing the cavity and spin linewidths should further strengthen the chiral response. More broadly, our results provide a general route for paramagnetic spin systems to achieve chiral spin-photon interactions in the microwave domain. This approach would substantially broaden the material candidates for developing nonreciprocal microwave quantum devices since the solid-state microwave cavity-QED platforms have been largely established with the paramagnetic spin ensembles such as the crystals doped with transition-metal\cite{Wilcox2022} or rare-earth ions\cite{Probst2013} and organic chromophores\cite{Breeze2017}, as well as the colour centres in diamond\cite{Breeze2018} and SiC\cite{Fawaz2025}.

\section*{Methods}

\subsection*{Materials and cavity}

A monocrystalline ruby cylinder was supplied by Inner Mongolia Jinghuan Electronic Materials Co., Ltd. (Hohhot, China). The crystal was $52\,\mathrm{mm}$ in diameter and $30.8\,\mathrm{mm}$ in height, with its cylinder axis parallel to the crystallographic $c$ axis. The cylindrical surface and both end faces were polished to a mirror finish. A ruby sample was analysed by glow-discharge mass spectrometry (GDMS) at Eurofins EAG Materials Sciences China.

The ruby crystal was supported by a polytetrafluoroethylene (PTFE) holder inside a cylindrical copper enclosure with an inner diameter of $103.6\,\mathrm{mm}$ and an internal height of $80\,\mathrm{mm}$. The effective enclosure height and the $\mathrm{WGH}_{17,0,0}$ resonance frequency were adjusted using a movable copper tuning plate. Two diametrically opposed loop antennas coupled microwave power into and out of the ruby cavity.

Finite-element simulations of the cavity modes were performed using COMSOL Multiphysics with the RF Module to identify the WGMs and calculate their field distributions, magnetic filling factors and circular-polarisation fractions. Details of the simulation geometry, material parameters, boundary conditions and calculation procedures are provided in Supplementary Information, section 3.

\subsection*{NZF-EPR spectroscopy}

External magnetic fields were generated by a pair of home-built Helmholtz coils aligned with the cylinder axis and the ruby $c$ axis. The magnetic field generated by the coils was calibrated using a Model 1600 Gauss/Tesla meter (Beijing Cuihai Jiacheng Magnetoelectric Technology Co., Ltd.). Near the operating bias field, the axial magnetic field across the WGM region had a relative spatial standard deviation of \mbox{$0.2\%$} (Supplementary Information, section 9). All microwave measurements were performed at room temperature without optical pumping.

Eleven cavity modes with resonance frequencies of $11.370$, $11.401$, $11.421$, $11.429$, $11.464$, $11.497$, $11.514$, $11.519$, $11.542$, $11.567$ and $11.610\,\mathrm{GHz}$ were used for the NZF-EPR measurements. At each resonance, the magnetic field was swept while the transmitted microwave signal was demodulated into $I$ and $Q$ output voltages and digitised using a TBS1202B digital oscilloscope (Tektronix). No magnetic-field modulation or phase-sensitive lock-in detection was applied. The $I$ and $Q$ traces at each resonance were jointly fitted to a complex Lorentzian model of both spin transitions to determine the resonance field $B_{\mathrm{res}}$. Each pair $(B_{\mathrm{res}},\omega_{\mathrm{c}}/2\pi)$ defined one experimental point in Fig.~\ref{fig:chiral-coupling}c. After correction for $I/Q$ mixing and cavity loading, the seven well-resolved modes gave \mbox{$\kappa_{\mathrm{s}}/2\pi=56\pm7\,\mathrm{MHz}$} (Supplementary Information, section~2).

\subsection*{Microwave transmission measurements}

The complex transmission coefficients $S_{12}$ and $S_{21}$ shown in Fig.~\ref{fig:nonreciprocal-transmission}a were measured using an N5230A PNA-L vector network analyser (Agilent Technologies), with the two loop antennas connected to ports 1 and 2. For each magnetic-field polarity, both coefficients were recorded during the same probe-frequency sweep across the $\mathrm{WGH}_{17,0,0}$ resonance without changing the probe or cable configuration. The VNA source power was $0\,\mathrm{dBm}$, and the magnetic-field and frequency steps were $0.2\,\mathrm{mT}$ and $23.4\,\mathrm{kHz}$, respectively. For the cavity characterisation shown in Fig.~\ref{fig:chiral-coupling}d, the loop-antenna orientations were adjusted from those used in Fig.~\ref{fig:nonreciprocal-transmission}a to resolve the two peaks of the WGM doublet, whose quality factor was determined according to the 3-dB bandwidth.

\subsection*{Input--output model for chiral spin-photon coupling}

\begingroup
\widowpenalty=10000
\clubpenalty=10000
The transmission spectra in Fig.~\ref{fig:nonreciprocal-transmission}c,d were calculated using a two-mode input--output model in which the CW and CCW modes of the \WGH{} resonance each couple to the \mbox{$\lvert-3/2\rangle\rightarrow\lvert-1/2\rangle$} and \mbox{$\lvert+3/2\rangle\rightarrow\lvert+1/2\rangle$} transitions of \Cr{}. We label the CW and CCW cavity modes by $\alpha\in\{\mathrm{CW},\mathrm{CCW}\}$ and the two spin transitions by $\eta=\Delta m_{\mathrm{s}}=\pm1$. Under the rotating-wave approximation, the system Hamiltonian is\cite{Bourhill2023}
\begin{gather}
\begin{aligned}
\frac{\hat{H}}{\hbar}
={}&\omega_{\mathrm{c}}\sum_{\alpha}\hat{a}_{\alpha}^{\dagger}\hat{a}_{\alpha}
+\sum_{i,\eta}\frac{\omega_\eta(B)}{2}\hat{\sigma}_{i,\eta}^z
+J\left(\hat{a}_{\mathrm{CW}}^{\dagger}\hat{a}_{\mathrm{CCW}}+\hat{a}_{\mathrm{CCW}}^{\dagger}\hat{a}_{\mathrm{CW}}\right)\\
&+\sum_{\alpha,i,\eta}\left(g_{\alpha i}^{(\eta)}\hat{a}_{\alpha}\hat{\sigma}_{i,\eta}^+
+\bigl(g_{\alpha i}^{(\eta)}\bigr)^*\hat{a}_{\alpha}^{\dagger}\hat{\sigma}_{i,\eta}^-\right).
\end{aligned}
\end{gather}
Here, $\hat{a}_{\alpha}^{\dagger}$ and $\hat{a}_{\alpha}$ are the creation and annihilation operators, respectively. The operators $\hat{\sigma}_{i,\eta}^+$, $\hat{\sigma}_{i,\eta}^-$ and $\hat{\sigma}_{i,\eta}^z$ are the raising, lowering and Pauli-$z$ operators for transition $\eta$ of the $i$th ion. The coefficient $g_{\alpha i}^{(\eta)}$ denotes the single-spin-photon coupling strength between transition $\eta$ of the $i$th \Cr{} centre and the cavity mode $\alpha$. The bare cavity modes were taken to be degenerate at angular frequency $\omega_{\mathrm{c}}$, with backscattering rate $J$. The two transition frequencies are $\omega_\eta(B)=\omega_0+\eta\gamma_{\mathrm{e}}B$, where $B$ is the signed axial magnetic field, $\omega_0$ is the zero-field angular frequency and $\gamma_{\mathrm{e}}$ is the axial electron gyromagnetic ratio.

In the rotating frame at the probe angular frequency $\omega$, the Heisenberg--Langevin equations are given by
\begin{gather}
\begin{aligned}
\frac{\mathrm{d}\langle\hat{a}_{\mathrm{CW}}\rangle}{\mathrm{d}t}
={}&\left(\mathrm{i}\Delta_{\mathrm{c}}-\frac{\kappa_{\mathrm{c}}}{2}\right)\langle\hat{a}_{\mathrm{CW}}\rangle
-\mathrm{i}J\langle\hat{a}_{\mathrm{CCW}}\rangle
-\mathrm{i}\sum_{i,\eta}\bigl(g_{\mathrm{CW},i}^{(\eta)}\bigr)^*\langle\hat{\sigma}_{i,\eta}^-\rangle
+\sum_{j=1}^{2}\sqrt{\kappa_j}\,e^{-\mathrm{i}m\phi_j}s_{j,\mathrm{in}},\\
\frac{\mathrm{d}\langle\hat{a}_{\mathrm{CCW}}\rangle}{\mathrm{d}t}
={}&\left(\mathrm{i}\Delta_{\mathrm{c}}-\frac{\kappa_{\mathrm{c}}}{2}\right)\langle\hat{a}_{\mathrm{CCW}}\rangle
-\mathrm{i}J\langle\hat{a}_{\mathrm{CW}}\rangle
-\mathrm{i}\sum_{i,\eta}\bigl(g_{\mathrm{CCW},i}^{(\eta)}\bigr)^*\langle\hat{\sigma}_{i,\eta}^-\rangle
+\sum_{j=1}^{2}\sqrt{\kappa_j}\,e^{\mathrm{i}m\phi_j}s_{j,\mathrm{in}},\\
\frac{\mathrm{d}\langle\hat{\sigma}_{i,\eta}^-\rangle}{\mathrm{d}t}
={}&\left(\mathrm{i}\Delta_\eta-\frac{\kappa_{\mathrm{s}}}{2}\right)\langle\hat{\sigma}_{i,\eta}^-\rangle
+\mathrm{i}\sum_{\alpha}g_{\alpha i}^{(\eta)}\langle\hat{a}_{\alpha}\hat{\sigma}_{i,\eta}^z\rangle.
\end{aligned}
\end{gather}
Here, $\Delta_{\mathrm{c}}=\omega-\omega_{\mathrm{c}}$ and $\Delta_\eta=\omega-\omega_\eta(B)$ are the cavity and spin detunings, respectively. The loaded cavity linewidth is $\kappa_{\mathrm{c}}=\kappa_0+\kappa_1+\kappa_2$, where $\kappa_0$ is the intrinsic cavity loss rate and $\kappa_j$ denotes the external coupling rate to port $j$. The quantities $s_{j,\mathrm{in}}$ and $s_{j,\mathrm{out}}$ represent the input and output field amplitudes at port $j$, respectively. For a port with effective azimuth $\phi_j$, the CW and CCW modes acquire phase factors $e^{-\mathrm{i}m\phi_j}$ and $e^{\mathrm{i}m\phi_j}$, respectively, where $m=17$ is the azimuthal mode number.

Under the mean-field and weak-excitation approximations, $\langle\hat{a}_{\alpha}\hat{\sigma}_{i,\eta}^z\rangle\simeq-P_{\mathrm{th}}\langle\hat{a}_{\alpha}\rangle$ for each transition\cite{RocaJerat2025,Lei2023}, and the collective spin-photon coupling strengths are expressed as\cite{Peng2026,VelluirePellat2025,Jenkins2013}
\begin{gather}
\begin{aligned}
g_{\alpha}^{(+1)}
&=\sqrt{\sum_i P_{\mathrm{th}}\bigl|g_{\alpha i}^{(+1)}\bigr|^2}
=\frac{g_{\perp}\mu_{\mathrm{B}}M}{2\hbar}
\sqrt{\rho_{\mathrm{pol}}\int_{\mathrm{ruby}}|B_{\alpha,R}^{\mathrm{zpf}}(\bm{r})|^2\,\mathrm{d}V}
\equiv g_0\sqrt{F_R^{(\alpha)}},\\
g_{\alpha}^{(-1)}
&=\sqrt{\sum_i P_{\mathrm{th}}\bigl|g_{\alpha i}^{(-1)}\bigr|^2}
=\frac{g_{\perp}\mu_{\mathrm{B}}M}{2\hbar}
\sqrt{\rho_{\mathrm{pol}}\int_{\mathrm{ruby}}|B_{\alpha,L}^{\mathrm{zpf}}(\bm{r})|^2\,\mathrm{d}V}
\equiv g_0\sqrt{F_L^{(\alpha)}}.
\end{aligned}
\end{gather}
Here, $M=\sqrt{3}$ is the dimensionless spin-transition matrix element for both transitions, and $B_{\alpha,R/L}^{\mathrm{zpf}}(\bm{r})$ denotes the RCP/LCP component of the zero-point magnetic field of cavity mode $\alpha$. The $\Delta m_{\mathrm{s}}=+1$ and $-1$ transitions couple selectively to the RCP and LCP fields, respectively, for either field polarity. The coupling scale $g_0$ represents the collective coupling associated with the total transverse magnetic field, while the circular-polarisation matching arising from the transition selection rules is included through $F_R^{(\alpha)}$ and $F_L^{(\alpha)}$, which denote the respective RCP and LCP fractions of the integrated transverse magnetic-field intensity within the ruby. The simulated circular-polarisation fractions (Supplementary Information, section~3) give $g_{\mathrm{CCW}}^{(+1)}=g_{\mathrm{CW}}^{(-1)}\equiv g_{\mathrm{d}}$ and $g_{\mathrm{CW}}^{(+1)}=g_{\mathrm{CCW}}^{(-1)}\equiv g_{\mathrm{m}}$.
Reversing the magnetic field interchanges the two transition frequencies but leaves these coupling strengths unchanged.

The input--output relation at port $j$ is\cite{Gardiner1985}
\begin{equation}
s_{j,\mathrm{out}}=s_{j,\mathrm{in}}-\sqrt{\kappa_j}\left(e^{\mathrm{i}m\phi_j}\langle\hat{a}_{\mathrm{CW}}\rangle+e^{-\mathrm{i}m\phi_j}\langle\hat{a}_{\mathrm{CCW}}\rangle\right).
\end{equation}
Solving the equations of motion at steady state with one port driven and including a reciprocal background $S_{\mathrm{bg}}$ gives the transmission coefficients
\begin{align}
S_{21}\equiv\frac{s_{2,\mathrm{out}}}{s_{1,\mathrm{in}}}
={}&S_{\mathrm{bg}}-\mathrm{i}\sqrt{\kappa_1\kappa_2}\,
\frac{D_{\mathrm{CW}}e^{-\mathrm{i}m(\phi_2-\phi_1)}+D_{\mathrm{CCW}}e^{\mathrm{i}m(\phi_2-\phi_1)}+2J\cos\!\left[m(\phi_1+\phi_2)\right]}
{D_{\mathrm{CW}}D_{\mathrm{CCW}}-J^2},\\
S_{12}\equiv\frac{s_{1,\mathrm{out}}}{s_{2,\mathrm{in}}}
={}&S_{\mathrm{bg}}-\mathrm{i}\sqrt{\kappa_1\kappa_2}\,
\frac{D_{\mathrm{CW}}e^{\mathrm{i}m(\phi_2-\phi_1)}+D_{\mathrm{CCW}}e^{-\mathrm{i}m(\phi_2-\phi_1)}+2J\cos\!\left[m(\phi_1+\phi_2)\right]}
{D_{\mathrm{CW}}D_{\mathrm{CCW}}-J^2},
\end{align}
\begin{samepage}
\raggedright
\noindent where \mbox{$D_\alpha=\Delta_{\mathrm{c}}+\mathrm{i}\kappa_{\mathrm{c}}/2-\sum_{\eta=\pm1}\bigl(g_\alpha^{(\eta)}\bigr)^2/(\Delta_\eta+\mathrm{i}\kappa_{\mathrm{s}}/2)$.}\par
\end{samepage}

The four transmission maps for both propagation directions and magnetic-field polarities were fitted using a common parameter set. With the coupling ratio $g_{\mathrm{d}}/g_{\mathrm{m}}$ fixed by the simulated circular-field fractions, the fit yielded \mbox{$g_{\mathrm{d}}/2\pi=\text{4.8}\,\mathrm{MHz}$} and \mbox{$g_{\mathrm{m}}/2\pi=\text{4.3}\,\mathrm{MHz}$}. The detailed derivation, thermal population calculation and parameter values are provided in Supplementary Information, sections 1 and 4.
\endgroup

\subsection*{Magnetometer operation and calibration}

For magnetometry, the cavity transmission was converted into an output voltage $V$ using the homodyne readout chain shown in Fig.~\ref{fig:magnetometry}a. Two microwave sources, an E8257D PSG (Keysight) and a SynthHD Pro (Windfreak Technologies), were compared using the source-dependent output-voltage noise of the homodyne readout chain, which is sensitive to microwave-source phase noise, and the former was used in this work (Supplementary Information, section 7). The microwaves were divided into signal and reference arms by a 6-dB directional coupler. In the signal arm, the microwave power and relative phase were adjusted using a variable attenuator and phase shifter, respectively, before the signal was amplified by a power amplifier and coupled into the cavity through the input loop antenna. A 20-dB directional coupler sampled the incident signal for power monitoring with an SA124B spectrum analyser (Signal Hound). The transmitted and reference signals were amplified by low-noise amplifiers with gains of 24 dB and 12 dB and applied to the RF and LO ports of an IQ mixer, respectively. The in-phase ($I$) and quadrature ($Q$) outputs of the IQ mixer were digitised using the oscilloscope function of an MFLI lock-in amplifier (Zurich Instruments). The criteria used to select the output for each transmission configuration as the magnetometer output are described in Supplementary Information, section 6. The noise amplitude spectral density of the same magnetometer output $V$ was acquired directly using the MFLI lock-in amplifier, with a sampling rate of $58.6\,\mathrm{kSa}\,\mathrm{s}^{-1}$, a frequency resolution of 7.2 Hz and 100 spectral averages.

To optimise the bias field and driving frequency of each transmission configuration, a two-dimensional map of $V$ as a function of the magnetic field and driving frequency was acquired at $P_{\mathrm{in}}=0\,\mathrm{dBm}$, with magnetic-field and driving-frequency steps of $0.02\,\mathrm{mT}$ and $50\,\mathrm{kHz}$, respectively. The operating frequency and bias point were selected by identifying the largest $|\mathrm{d}V/\mathrm{d}B|$ within a locally linear region (Fig.~\ref{fig:magnetometry}b for the dip configuration). The optimisation results for the peak configuration are shown in Supplementary Information, section 6.

For the optimisation of the driving power used for each configuration, $P_{\mathrm{in}}$ was varied from $0$ to $24\,\mathrm{dBm}$ in $3\,\mathrm{dB}$ increments. At each power, the output voltage was recorded as the magnetic field was swept around the selected bias point with the drive fixed at the resonant operating frequency. A linear fit to the voltage response near the bias point yielded the resonant responsivity, $\left|\mathrm{d}V/\mathrm{d}B\right|$ (Fig.~\ref{fig:magnetometry}d, inset).
The output-voltage noise amplitude spectral densities were measured both on resonance, $S_{V,\mathrm{res}}^{1/2}(f)$, and off resonance, $S_{V,\text{off-res}}^{1/2}(f)$. For power optimisation, the projected magnetic-field sensitivity was calculated from the off-resonance noise spectrum and the resonant responsivity, $S_{B,\mathrm{proj}}^{1/2}(f)=S_{V,\text{off-res}}^{1/2}(f)/\left|\mathrm{d}V/\mathrm{d}B\right|$.
For both configurations, $24\,\mathrm{dBm}$ was selected for subsequent measurements because it gave the lowest median projected sensitivity over $20$--$29.3\,\mathrm{kHz}$ among the powers tested (Supplementary Information, section 6).

\subsection*{Moving-target detection}

The moving-target measurements were performed using the same homodyne readout chain without an externally applied magnetic bias. A DET10A2 Si biased photodetector (Thorlabs) positioned away from the ruby cavity was employed to detect the passage of the mini 4WD and trigger the data acquisition through the trigger input of the MFLI lock-in amplifier. Following each trigger, the magnetometer output was recorded for $2.24\,\mathrm{s}$ at a sampling rate of $7.32\,\mathrm{kSa}\,\mathrm{s}^{-1}$. The corresponding single-sided Fourier spectrum was acquired from the same output-voltage signal using the spectrum-analyser function of the MFLI, with a frequency resolution of $0.45\,\mathrm{Hz}$.

The motion speeds reported in Fig.~\ref{fig:moving-target}c were calculated by dividing the known travel distance between the upper- and lower-track detection positions by the measured temporal separation between the corresponding magnetic signals. Continuous wavelet transforms using an analytic Morse wavelet were applied to the time-domain signals to resolve the evolution of their frequency components with time. Details of the zero-bias calibration and moving-target control measurements are provided in Supplementary Information, section 8.

\section*{Acknowledgements}
We thank Mark Oxborrow, Wern Ng, Max Attwood and Dazhi Xu for valuable discussions.

We acknowledge the support of the Science Challenge Project (Grant No. TZ2025017). H.~W.~acknowledges the support of the National Natural Science Foundation of China (No.~12574382 and No.~12204040), the Young Elite Scientists Sponsorship Program of the Beijing High Innovation Plan (Grant No.~20250800), Fundamental and Interdisciplinary Disciplines Breakthrough Plan of the Ministry of Education of China (JYB2025XDXM115), the Fundamental Research Funds for the Central Universities and the Beijing Institute of Technology Research Fund Program for Young Scholars (Grant No. XSQD-6120230016).

\clearpage

\begingroup
\setupSupplementaryLayout

\begin{center}
{\Large\bfseries Supplementary Information\par}
\vspace{1.2em}
{\LARGE\bfseries Chirality-induced microwave nonreciprocity in a paramagnetic crystal at room temperature\par}
\vspace{1.5em}
{\large Qiuhong Luo,$^{1,2,3}$ Hao Wu,$^{1,2,3,*}$ Dongfei Wang,$^{2,3}$ and Qing Zhao$^{1,2,3}$\par}
\vspace{1em}
{\small
$^{1}$Center for Quantum Technology Research, School of Physics, Beijing Institute of Technology, Beijing 100081, China\\[0.35em]
$^{2}$Key Laboratory of Advanced Optoelectronic Quantum Architecture and Measurements (MOE), State Key Laboratory of Chips and Systems for Advanced Light Field Display, School of Physics, Beijing Institute of Technology, Beijing 100081, China\\[0.35em]
$^{3}$Beijing Key Laboratory of Quantum Matter State Control and Ultra-Precision Measurement Technology, School of Physics, Beijing Institute of Technology, Beijing 100081, China\\[0.7em]
$^{*}$Correspondence: \href{mailto:hao.wu@bit.edu.cn}{hao.wu@bit.edu.cn}
}
\end{center}

\clearpage
\tableofcontents
\clearpage

\section{S1. Thermal spin polarisation and number of polarised spins}
\label{sec:thermal-polarization}

In thermal equilibrium, the occupation probability of a spin state with energy $E_i$ follows the Boltzmann distribution\cite{SI:Wilcox2022},
\begin{equation}
p_i=\frac{e^{-E_i/(k_{\mathrm B}T)}}{\sum_j e^{-E_j/(k_{\mathrm B}T)}}.
\label{eq:boltzmann}
\end{equation}
Here $k_{\mathrm B}$ is the Boltzmann constant, and $T=293\,\mathrm{K}$ corresponds to room temperature. In the near-zero-field regime, the Zeeman energy shift is negligible compared with the ZFS, so the $\lvert m_{\mathrm{s}}=\pm3/2\rangle$ and $\lvert m_{\mathrm{s}}=\pm1/2\rangle$ spin doublets have energies $E_{\pm3/2}=D$ and $E_{\pm1/2}=-D$, respectively. With $D/h=-5.7465\,\mathrm{GHz}$\cite{SI:Chang1978}, Eq.~\eqref{eq:boltzmann} yields $p_{\pm3/2}=0.250235$ and $p_{\pm1/2}=0.249765$. Therefore, relative to the total \Cr{} population, the two spin transitions $\lvert m_{\mathrm{s}}=+3/2\rangle\leftrightarrow\lvert m_{\mathrm{s}}=+1/2\rangle$ and $\lvert m_{\mathrm{s}}=-3/2\rangle\leftrightarrow\lvert m_{\mathrm{s}}=-1/2\rangle$ have the same effective thermal polarisation, $P_{\mathrm{th}}=|p_{+3/2}-p_{+1/2}|=|p_{-3/2}-p_{-1/2}|=4.7\times10^{-4}$.

The glow discharge mass spectrometry (GDMS) measurement gives an elemental Cr mass fraction of $w_{\mathrm{Cr}}=1.5\times10^{-3}$. At this concentration, Cr substitution is dilute enough that the sapphire host lattice can be treated as unchanged, with each \Cr{} ion replacing one Al site. The corresponding \Cr{} number density is
\begin{equation}
\rho=\frac{N_{\mathrm{Al}}}{V_{\mathrm{cell}}}\,w_{\mathrm{Cr}}\frac{M_{\AlO}}{2M_{\mathrm{Cr}}}.
\label{eq:cr-density}
\end{equation}
Here $V_{\mathrm{cell}}=0.2548\,\mathrm{nm}^3$ is the sapphire unit-cell volume\cite{SI:Newnham1962}, $N_{\mathrm{Al}}=12$ is the number of Al sites per unit cell\cite{SI:Wilcox2022}, and $M_{\AlO}=101.96\,\mathrm{g\,mol^{-1}}$ and $M_{\mathrm{Cr}}=52.00\,\mathrm{g\,mol^{-1}}$ are the molar masses. Using the measured $w_{\mathrm{Cr}}$ gives $\rho=6.9\times10^{19}\,\mathrm{cm^{-3}}$.
The polarised spin density for one electronic transition is therefore $\rho_{\mathrm{pol}}=P_{\mathrm{th}}\rho=3.3\times10^{16}\,\mathrm{cm^{-3}}$.

The finite-element simulations described in Section~S3 give a magnetic mode volume $V_{\mathrm{WGM}}=3.33\times10^{-6}\,\mathrm{m^3}$ and a magnetic filling factor $\zeta=0.92$. The effective number of \Cr{} spins interacting with the WGM field is $N_{\mathrm{eff}}=\rho\zeta V_{\mathrm{WGM}}=2.1\times10^{20}$, and the corresponding effective number of thermally polarised spins is $N_{\mathrm{pol}}=P_{\mathrm{th}}N_{\mathrm{eff}}=1.0\times10^{17}$.

\section{\texorpdfstring{S2. \Cr{} EPR transitions and spin linewidth in ruby}{S2. Cr3+ EPR transitions and spin linewidth in ruby}}
\label{sec:epr-analysis}

For a static magnetic field $\boldsymbol{B}=B\hat{\boldsymbol{z}}$ applied along the crystallographic $c$ axis of ruby, the ground-state spin Hamiltonian of \Cr{} ($S=3/2$) in Eq.~(1) of the main text reduces to
\begin{equation}
\mathcal{H}(B)=g_{\parallel}\mu_{\mathrm{B}}BS_z+D\left[S_z^2-\frac{1}{3}S(S+1)\right],
\label{eq:axial-hamiltonian}
\end{equation}
with the room-temperature values $g_{\parallel}=1.9817$ and $D/h=-5.7465\,\mathrm{GHz}$\cite{SI:Chang1978}. In the $\lvert m_{\mathrm{s}}\rangle$ basis, the four eigenvalues of $\mathcal{H}(B)$ are
\begin{equation}
\frac{E_{\pm 1/2}(B)}{\hbar}=+\frac{\omega_0}{2}\pm\frac{1}{2}\gamma_{\mathrm{e}}B,
\qquad
\frac{E_{\pm 3/2}(B)}{\hbar}=-\frac{\omega_0}{2}\pm\frac{3}{2}\gamma_{\mathrm{e}}B,
\label{eq:spin-levels}
\end{equation}
where $\omega_0/2\pi=2\lvert D\rvert/h\;\approx11.49\,\mathrm{GHz}$ is the zero-field splitting and $\gamma_{\mathrm{e}}/2\pi=g_{\parallel}\mu_{\mathrm{B}}/h\;\allowbreak\approx28\,\mathrm{MHz\,mT^{-1}}$ is the axial gyromagnetic ratio. The two magnetic-dipole-allowed transitions between the $\lvert m_{\mathrm{s}}=\pm3/2\rangle$ and $\lvert m_{\mathrm{s}}=\pm1/2\rangle$ doublets have angular frequencies
\begin{equation}
\begin{aligned}
\frac{E_{-1/2}(B)-E_{-3/2}(B)}{\hbar} &= \omega_0+\gamma_{\mathrm{e}}B \qquad (\Delta m_{\mathrm{s}}=+1),\\
\frac{E_{+1/2}(B)-E_{+3/2}(B)}{\hbar} &= \omega_0-\gamma_{\mathrm{e}}B \qquad (\Delta m_{\mathrm{s}}=-1).
\end{aligned}
\label{eq:zeeman-branches}
\end{equation}
The two transition frequencies in \mbox{Eq.~\eqref{eq:zeeman-branches}} can be written as \mbox{$\omega_\eta(B)=\omega_0+\eta\gamma_{\mathrm{e}}B$}, where \mbox{$\eta=\Delta m_{\mathrm{s}}=\pm1$}. For \mbox{$B>0$}, the \mbox{$\eta=+1$} transition has the higher frequency. This ordering reverses for~$B<0$.

In the homodyne NZF-EPR measurements, the IQ-demodulated complex output $Z(B)=I(B)+\mathrm{i}Q(B)$ carries an off-resonance baseline $Z_0=I_0+\mathrm{i}Q_0$ and a phase rotation $e^{\mathrm{i}\varphi}$ that mixes the absorptive and dispersive quadratures\cite{SI:Wilcox2022}. Within our NZF-EPR frequency range ($\omega_{\mathrm{c}}/2\pi=11.370\text{--}11.610\,\mathrm{GHz}$), the room-temperature \Cr{} linewidth is comparable to the Zeeman splitting, so both transition branches contribute to the measured response\cite{SI:Wilcox2022}. We jointly fit the measured $I(B)$ and $Q(B)$ signals using a two-branch complex Lorentzian lineshape\cite{SI:Joshi2004,SI:Deng2006}:
\begin{equation}
I(B)+\mathrm{i}Q(B)=Z_0-Ae^{\mathrm{i}\varphi}\left[
\frac{1}{1+\mathrm{i}s\dfrac{B-B_{\mathrm{res}}}{\Gamma}}
+\frac{1}{1-\mathrm{i}s\dfrac{B+B_{\mathrm{res}}}{\Gamma}}\right].
\label{eq:two-branch-lorentzian}
\end{equation}
Here, $s=\operatorname{sgn}(\omega_0-\omega_{\mathrm{c}})$, \mbox{$B_{\mathrm{res}}$} is the magnitude of the resonance field, \mbox{$A>0$} is the absorption amplitude of each branch, and \mbox{$\Gamma$} is the half-width at half-maximum.

After subtraction of the fitted baseline $Z_0$, a phase rotation by $-\varphi$ separates the absorptive and dispersive quadratures:
\[
I_{\mathrm{abs}}(B)+\mathrm{i}Q_{\mathrm{disp}}(B)=e^{-\mathrm{i}\varphi}\big[I(B)+\mathrm{i}Q(B)-Z_0\big].
\]
Fig.~\ref{fig:s1}a,b illustrates the effect of phase correction \mbox{($\varphi=+41.5^\circ$)} for the $11.370\,\mathrm{GHz}$ cavity mode. The solid lines represent the two-branch Lorentzian fit before and after correction. The fitted raw $I(B)$ trace exhibits a minimum at $4.84\,\mathrm{mT}$. After correction, the absorption dip becomes nearly symmetric about the fitted resonance field $B_{\mathrm{res}}=4.25\pm0.03\,\mathrm{mT}$. Repeating this joint fit across all 11 cavity modes yields the EPR data points $(B_{\mathrm{res}},\omega_{\mathrm{c}}/2\pi)$ plotted in Fig.~1c.

When a cavity mode of loaded quality factor $Q_{\mathrm{L}}$ is driven on the spin resonance, the EPR line can be broadened through a mechanism analogous to radiation damping in nuclear magnetic resonance\cite{SI:Bloembergen1954}. In the single-transition approximation, the observed linewidth and normalised absorption amplitude are given by\cite{SI:Bruce1956}:
\begin{equation}
\Delta\omega_{\mathrm{obs}}=(1+\xi)\kappa_{\mathrm{s}},\qquad
\frac{A}{\lvert Z_0\rvert}=\frac{\xi}{1+\xi},
\label{eq:observed-linewidth}
\end{equation}
where $\Delta\omega_{\mathrm{obs}}=2\gamma_{\mathrm{e}}\Gamma$ and $\xi\propto Q_{\mathrm{L}}\zeta$, with $\zeta$ denoting the magnetic filling factor of the cavity mode. Eliminating $\xi$ yields
\begin{equation}
\kappa_{\mathrm{s}}=\Delta\omega_{\mathrm{obs}}
\left(1-\frac{A}{\lvert Z_0\rvert}\right).
\label{eq:loading-correction}
\end{equation}

\begin{figure}[t]
  \centering
  \includegraphics[width=1.0\linewidth]{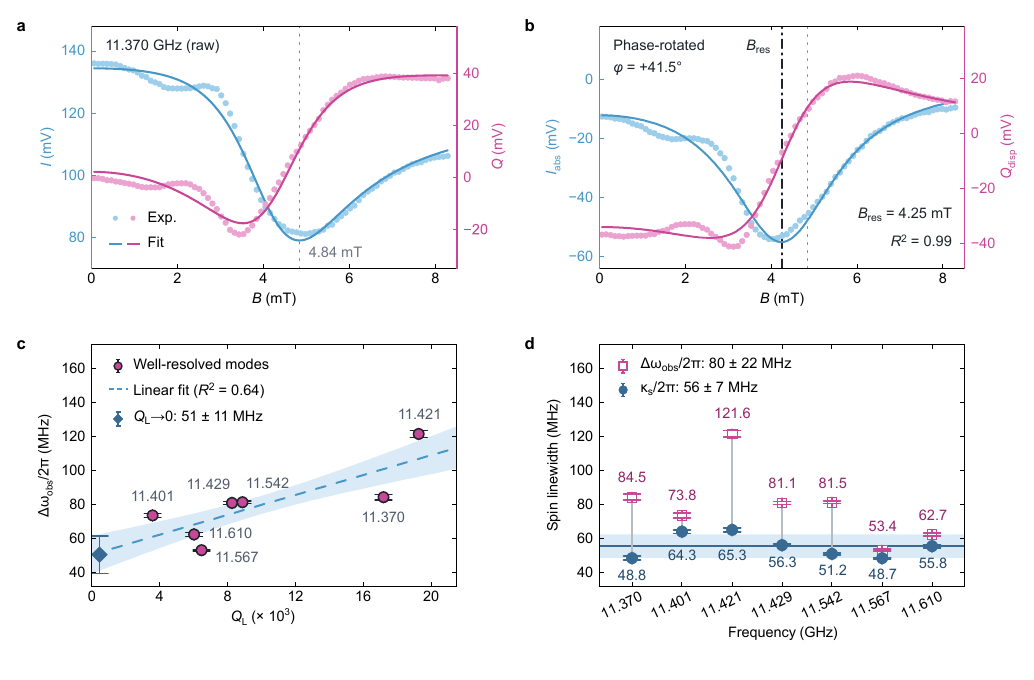}
  \caption{\textbf{Spin linewidth of ruby from NZF-EPR measurements.}
  \textbf{a}, Raw in-phase ($I$) and quadrature ($Q$) signals at $11.370\,\mathrm{GHz}$.
  \textbf{b}, $I$ and $Q$ signals after phase correction. In \textbf{a,b}, dots show the data and solid lines show the two-branch fit. The light grey dashed line and the black dash-dot line mark the minimum of the raw-$I(B)$ fit and the phase-corrected $B_{\mathrm{res}}$.
  \textbf{c}, Observed linewidth $\Delta\omega_{\mathrm{obs}}/2\pi$ versus loaded quality factor $Q_{\mathrm{L}}$ for seven cavity modes. The diamond marks the extrapolated intercept.
  \textbf{d}, Linewidths before (squares) and after (circles) correction for cavity loading. The shaded bands represent the standard error of the linear fit in \textbf{c} and the standard deviation about the mean corrected linewidth in \textbf{d}. Error bars indicate standard errors from the fits.}
  \label{fig:s1}
\end{figure}

Four spectra ($11.464$, $11.497$, $11.514$ and $11.519\,\mathrm{GHz}$) were excluded from the linewidth analysis because of incomplete field sweeps. For the remaining seven modes, the loaded quality factors measured independently by VNA ($Q_{\mathrm{L}}=3.58\times10^3\text{--}1.93\times10^4$) correlate with the observed linewidths ($\Delta\omega_{\mathrm{obs}}/2\pi=53\text{--}122\,\mathrm{MHz}$), as indicated in Eq.~\eqref{eq:observed-linewidth}. Linear extrapolation of the linewidth to $Q_{\mathrm{L}}=0$ gives \mbox{$51\pm11$}$\,\mathrm{MHz}$ (Fig.~\ref{fig:s1}c). Applying Eq.~\eqref{eq:loading-correction} reduces the mean linewidth across the seven modes from \mbox{$80\pm22$}$\,\mathrm{MHz}$ to $\kappa_{\mathrm{s}}/2\pi=$\,\mbox{$56\pm7$}$\,\mathrm{MHz}$ (Fig.~\ref{fig:s1}d), consistent with the $Q_{\mathrm{L}}\to 0$ intercept.

\FloatBarrier

\section{S3. Cavity design and characterisation of the WGH mode}
\label{sec:wgh-mode}

To design a cavity supporting a whispering-gallery mode with a predominantly transverse microwave magnetic field near the \Cr{} zero-field transition at $11.49\,\mathrm{GHz}$, we performed three-dimensional eigenfrequency simulations in COMSOL Multiphysics. The relative permittivity tensor of ruby was taken as $\boldsymbol{\varepsilon}_{\mathrm r}=\operatorname{diag}(9.4,9.4,11.5)$, with the $z$ axis parallel to the crystallographic $c$ axis. The copper enclosure was modelled using an impedance boundary condition with an electrical conductivity of $\sigma=5.7\times10^7\,\mathrm{S\,m^{-1}}$. Using the sapphire cavity geometry reported by Bourgeois \textit{et al.}\cite{SI:Bourgeois2005} as a reference, we adjusted the dimensions to place the $\mathrm{WGH}_{17,0,0}$ resonance near $11.49\,\mathrm{GHz}$. The model comprised a ruby cylinder (diameter $52\,\mathrm{mm}$, height $30.8\,\mathrm{mm}$) and a copper enclosure (internal diameter $103.6\,\mathrm{mm}$) with an effective cavity height of $50\,\mathrm{mm}$, set by the tuning plate, without the polytetrafluoroethylene (PTFE) holder. Fig.~\ref{fig:wgh-characterization}a shows the simulated field on transverse ($xy$) and longitudinal ($xz$) cross-sections. The field is concentrated near the ruby circumference and is predominantly transverse, with a strong radial component characteristic of a WGH mode. In $\mathrm{WGH}_{m,n,p}$, $m$, $n$, and $p$ denote the azimuthal, radial, and axial indices, respectively. The transverse-plane field magnitude has 34 azimuthal antinodes (Fig.~\ref{fig:wgh-characterization}b), corresponding to $2|m|$ and giving $m=17$. No additional radial or axial nodes are present, corresponding to $n=p=0$ in our convention and identifying the mode as $\mathrm{WGH}_{17,0,0}$.

We then constructed the cavity following this design and measured its transmission from 9 to $13\,\mathrm{GHz}$ using a vector network analyser connected to two antenna probes mounted on the copper-enclosure sidewall. As an independent check of the simulation, the measured high-$Q$ resonances matched the simulated $\mathrm{WGE}_{m,0,0}$ mode family for $m=12$--16, with relative frequency deviations below 0.16\% (Fig.~\ref{fig:wgh-characterization}c), supporting the validity of the simulation. Using loop probes, we subsequently observed only one pair of high-$Q$ resonances within a $100$-MHz window around $11.49\,\mathrm{GHz}$ (Fig.~1d). The simulation yields the corresponding degenerate WGH resonance rather than the experimentally resolved doublet. The latter arises from symmetry-breaking backscattering, as discussed in the main text. The resonance used in this work near $11.509\,\mathrm{GHz}$ differed from the simulated $\mathrm{WGH}_{17,0,0}$ resonance by $17\,\mathrm{MHz}$, corresponding to a relative deviation of approximately 0.15\%. Together with the calculated field structure, this agreement supports assignment of the measured resonance pair to the $\mathrm{WGH}_{17,0,0}$ mode.

From the three-dimensional simulated field, we also calculated the magnetic mode volume of the $\mathrm{WGH}_{17,0,0}$ mode and its magnetic filling factor within the ruby,
\begin{equation}
V_{\mathrm{WGM}}=
\frac{\displaystyle\int_{\mathrm{all}}\!\left|\boldsymbol{B}(\boldsymbol{r})\right|^2\,\mathrm{d}V}
{\left|\boldsymbol{B}_{\max}\right|^2}
=3.33\times10^{-6}\,\mathrm{m^3},
\label{eq:wgm-mode-volume}
\end{equation}
\begin{equation}
\zeta=
\frac{\displaystyle\int_{\mathrm{ruby}}\!\left|\boldsymbol{B}(\boldsymbol{r})\right|^2\,\mathrm{d}V}
{\displaystyle\int_{\mathrm{all}}\!\left|\boldsymbol{B}(\boldsymbol{r})\right|^2\,\mathrm{d}V}
=0.92.
\label{eq:magnetic-filling-factor}
\end{equation}
Here $\boldsymbol{B}(\boldsymbol{r})$ is the microwave magnetic-field amplitude, $\boldsymbol{B}_{\max}$ is its maximum magnitude, and ``all'' denotes integration over the entire electromagnetic domain inside the copper enclosure.

\begin{figure}[t]
  \centering
  \includegraphics[width=1.0\linewidth]{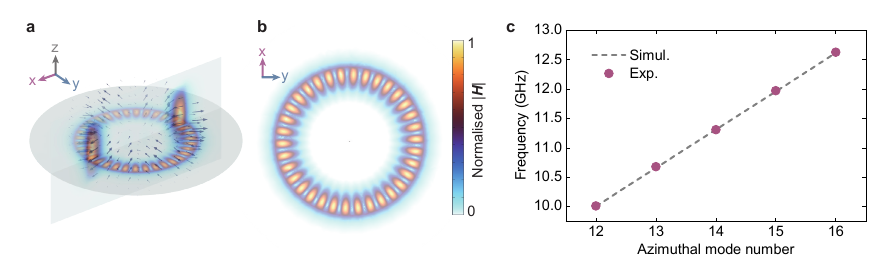}
  \caption{\textbf{Simulated field structure and matching of measured and simulated modes.} \textbf{a}, Simulated magnetic-field distribution of the $\mathrm{WGH}_{17,0,0}$ mode on transverse ($xy$) and longitudinal ($xz$) cross-sections, extracted from the three-dimensional simulation. Colour shows the normalised magnetic-field magnitude, $|\boldsymbol{H}|$. Arrows indicate the local magnetic-field direction, with lengths proportional to the magnitude of the displayed vector. \textbf{b}, Magnetic-field magnitude in the $xy$-plane, showing 34 azimuthal antinodes corresponding to $m=17$. \textbf{c}, Measured and simulated resonance frequencies of the $\mathrm{WGE}_{m,0,0}$ mode family for $m=12$--16.}
  \label{fig:wgh-characterization}
\end{figure}
\FloatBarrier

To calculate the polarisation of the individual travelling-wave modes, we used a two-dimensional axisymmetric eigenfrequency model in COMSOL Multiphysics. In this formulation, the azimuthal dependence of the electromagnetic field is represented as $\boldsymbol{E}(r,\phi,z)=\widetilde{\boldsymbol{E}}(r,z)e^{-im\phi}$. The two counter-propagating solutions were obtained by setting $m=+17$ and $m=-17$, corresponding to opposite azimuthal phase dependences $e^{-i17\phi}$ and $e^{+i17\phi}$, respectively. All material parameters and boundary conditions were kept identical to those used in the three-dimensional model. These two solutions are denoted by counterclockwise (CCW) and clockwise (CW), respectively, following the circulation convention adopted in the main text, and correspond to the $\mathrm{WGH}_{17,0,0}$ resonance identified in the three-dimensional calculation. Fig.~\ref{fig:travelling-waves}a shows the magnetic-field magnitudes and in-plane field directions of the CW and CCW solutions within the ruby.

To characterise the polarisation of the CW and CCW modes, we expressed the transverse microwave magnetic field in the circular-polarisation basis. The complex radial and azimuthal components $B_r$ and $B_\phi$ obtained from COMSOL are combined to give the right- and left-circularly polarised (RCP and LCP) components, $B_R$ and $B_L$, respectively, using the convention
\begin{equation}
B_R=B_r-iB_\phi,
\qquad
B_L=B_r+iB_\phi.
\label{eq:circular-components}
\end{equation}
The same definitions apply separately to the CW and CCW solutions. For each travelling-wave mode $\alpha\in\{\mathrm{CW},\mathrm{CCW}\}$, the integrated RCP/LCP fractions of the transverse microwave magnetic field intensity within the ruby are
\begin{equation}
F_{R/L}^{(\alpha)}=
\frac{\displaystyle\int_{\mathrm{ruby}}\!\left|B_{\alpha,R/L}(\boldsymbol{r})\right|^2\,\mathrm{d}V}
{\displaystyle\int_{\mathrm{ruby}}\!\left[\left|B_{\alpha,R}(\boldsymbol{r})\right|^2+\left|B_{\alpha,L}(\boldsymbol{r})\right|^2\right]\,\mathrm{d}V}.
\label{eq:circular-fractions}
\end{equation}
\par\nointerlineskip\indent Fig.~\ref{fig:travelling-waves}b shows the normalised squared magnitudes $|B_L|^2$ and $|B_R|^2$ for $m=+17$ over the copper-cavity cross-section, whereas the integration in Eq.~\eqref{eq:circular-fractions} is restricted to the ruby volume. For the CCW solution ($m=+17$), the calculation gives $F_R^{\textrm{(CCW)}}=\text{0.55}$ and $F_L^{\textrm{(CCW)}}=\text{0.45}$. For the CW solution ($m=-17$), the fractions are exchanged, giving $F_R^{\textrm{(CW)}}=\text{0.45}$ and $F_L^{\textrm{(CW)}}=\text{0.55}$.

\begin{figure}[t]
  \centering
  \includegraphics[width=1.0\linewidth]{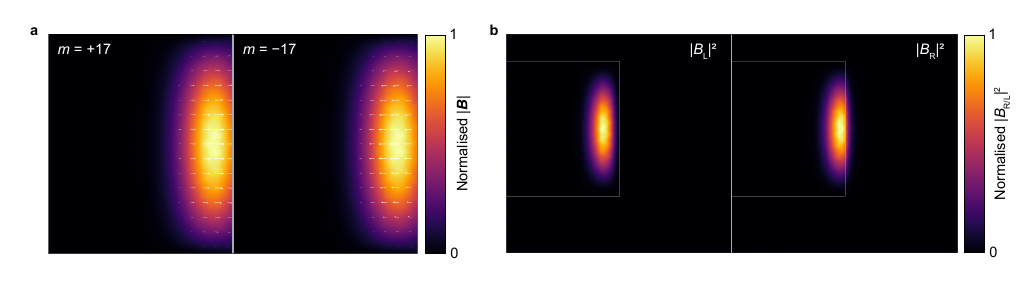}
  \caption{\textbf{Travelling-wave fields and circular-polarisation components.} \textbf{a}, Normalised magnetic-field magnitude, $|\boldsymbol{B}|$, on the radial--axial cross-section within the ruby for the CCW ($m=+17$) and CW ($m=-17$) solutions. Arrows show the in-plane magnetic-field vectors, with their lengths proportional to the corresponding vector magnitudes. \textbf{b}, Normalised squared magnitudes of the LCP and RCP magnetic-field components, $|B_L|^2$ and $|B_R|^2$, respectively, for $m=+17$ over the copper-cavity cross-section. The outlined rectangle marks the ruby domain.}
  \label{fig:travelling-waves}
\end{figure}
\FloatBarrier

\section[S4. Theory of chiral spin-photon coupling and nonreciprocal transmission]{S4. Theory of chiral spin-photon coupling and\\nonreciprocal transmission}
\label{sec:chiral-theory}
\begingroup

\subsection*{Circular polarisation and single spin-photon coupling}

Let $\boldsymbol{B}_{\alpha}(\boldsymbol{r})$ denote the complex magnetic-field amplitude of cavity mode $\alpha\in\{\mathrm{CW},\mathrm{CCW}\}$, with the ruby $c$ axis taken as the quantisation axis $z$. The transverse magnetic field is expressed in the circular basis as
\begin{equation}
B_{\alpha,R}=B_{\alpha,x}-iB_{\alpha,y},
\qquad
B_{\alpha,L}=B_{\alpha,x}+iB_{\alpha,y}.
\label{eq:theory-circular-basis}
\end{equation}
Here, $B_{\alpha,x}$ and $B_{\alpha,y}$ are generally complex field amplitudes of the travelling-wave mode. Therefore, $B_{\alpha,R}^{*}$ is not, in general, equal to $B_{\alpha,L}$.\cite{SI:Sharma2021}

With the dimensionless spin raising and lowering operators $S_{i,\pm}=S_{i,x}\pm iS_{i,y}$, the transverse magnetic-dipole interaction of the $i$th \Cr{} centre can be written as
\begin{equation}
\frac{\widehat{H}_{\mathrm{int},i}^{(\alpha)}}{\hbar}
=\frac{g_{\perp}\mu_{\mathrm B}}{2\hbar}
\left[S_{i,+}B_{\alpha,R}(\boldsymbol{r}_i)+S_{i,-}B_{\alpha,L}(\boldsymbol{r}_i)\right].
\label{eq:single-spin-dipole}
\end{equation}
Here, $g_{\perp}$ is the transverse electron $g$ factor and $\mu_{\mathrm B}$ is the Bohr magneton.

In Eq.~\eqref{eq:single-spin-dipole}, $S_+$ and $S_-$ couple the $\Delta m_{\mathrm{s}}=+1$ and $-1$ transitions to the RCP and LCP fields, respectively\cite{SI:Miyahira2021,SI:Goryachev2014}.
Projecting the spin operators onto the two-level subspace of each transition $\eta=\pm1$, we define the transition operators $\widehat{\sigma}_{i,\eta}^{+}=\lvert-\eta/2\rangle_i\langle-3\eta/2\rvert$ and $\widehat{\sigma}_{i,\eta}^{-}=(\widehat{\sigma}_{i,\eta}^{+})^\dagger$.
For the quantised cavity magnetic field \mbox{$\widehat{\mathbf B}_\alpha=\mathbf B_{\alpha}^{\mathrm{zpf}}\widehat a_\alpha+\mathbf B_{\alpha}^{\mathrm{zpf}*}\widehat a_\alpha^\dagger$}, the rotating-wave approximation gives
\begin{gather}
\frac{\widehat{H}_{\mathrm{int},i}^{(\alpha)}}{\hbar}
=\sum_{\eta=\pm1}\left[
g_{\alpha i}^{(\eta)}\widehat a_\alpha\widehat{\sigma}_{i,\eta}^{+}
+\bigl(g_{\alpha i}^{(\eta)}\bigr)^*\widehat a_\alpha^\dagger\widehat{\sigma}_{i,\eta}^{-}
\right],
\label{eq:rwa-single-spin}
\end{gather}
where the respective single-spin coupling rates for the $\Delta m_{\mathrm{s}}=+1$ and $-1$ transitions are
\begin{gather}
g_{\alpha i}^{(+1)}=\frac{g_{\perp}\mu_{\mathrm B}M}{2\hbar}B_{\alpha,R}^{\mathrm{zpf}}(\mathbf r_i),
\qquad
g_{\alpha i}^{(-1)}=\frac{g_{\perp}\mu_{\mathrm B}M}{2\hbar}B_{\alpha,L}^{\mathrm{zpf}}(\mathbf r_i).
\label{eq:single-spin-coupling}
\end{gather}
Here,
$B_{\alpha,R}^{\mathrm{zpf}}(\boldsymbol{r}_i)$ and $B_{\alpha,L}^{\mathrm{zpf}}(\boldsymbol{r}_i)$ are the RCP and LCP components of the zero-point magnetic-field amplitude, $\widehat{a}_{\alpha}$ is the photon annihilation operator, and $\widehat{\sigma}_{i,\eta}^{+}$ excites ion $i$ for either sign of $\eta$.
For $S=3/2$, both spin matrix elements have magnitude $M=\lvert\langle-1/2\rvert S_+\lvert-3/2\rangle\rvert=\lvert\langle+1/2\rvert S_-\lvert+3/2\rangle\rvert=\sqrt{3}$\cite{SI:VelluirePellat2025}.

The $\Delta m_{\mathrm{s}}=+1$ and $-1$ transitions exchange frequencies upon magnetic-field reversal but remain selectively coupled to the RCP and LCP fields, respectively.

\subsection*{Ensemble response and collective coupling}

The spin-photon interaction Hamiltonian is
\begin{gather}
\frac{\widehat H_{\mathrm{int}}}{\hbar}
=\sum_{\alpha,i,\eta}\left[
g_{\alpha i}^{(\eta)}\widehat a_\alpha\widehat{\sigma}_{i,\eta}^{+}
+\bigl(g_{\alpha i}^{(\eta)}\bigr)^*\widehat a_\alpha^\dagger\widehat{\sigma}_{i,\eta}^{-}
\right].
\label{eq:ensemble-hamiltonian}
\end{gather}
Using the mean-field and weak-excitation approximations stated in Methods\cite{SI:Lei2023}, the steady-state solution of $\frac{\mathrm{d}\langle\widehat{\sigma}_{i,\eta}^-\rangle}{\mathrm{d}t}$ in Eq.~(3) is
\begin{gather}
\langle\widehat{\sigma}_{i,\eta}^-\rangle
=\frac{P_{\mathrm{th}}}{\Delta_\eta+i\kappa_{\mathrm{s}}/2}
\left[g_{\mathrm{CW},i}^{(\eta)}\langle\widehat{a}_{\mathrm{CW}}\rangle
+g_{\mathrm{CCW},i}^{(\eta)}\langle\widehat{a}_{\mathrm{CCW}}\rangle\right],
\label{eq:steady-spin-amplitude}
\end{gather}
where $\Delta_\eta=\omega-\omega_\eta(B)$ and $P_{\mathrm{th}}$ is the population difference for each transition (Section~S1).
Substituting Eq.~\eqref{eq:steady-spin-amplitude} into the term $-i\sum_{i,\eta}\bigl(g_{\alpha i}^{(\eta)}\bigr)^*\langle\hat\sigma_{i,\eta}^-\rangle$ in Eq.~(3) gives
\begingroup
\thinmuskip=1mu \medmuskip=2mu \thickmuskip=3mu
\begin{subequations}\label{eq:spin-self-energy}
\begin{gather}
-i\sum_{i,\eta}\bigl(g_{\mathrm{CW},i}^{(\eta)}\bigr)^*\langle\widehat{\sigma}_{i,\eta}^-\rangle
=-i\sum_{i,\eta}\frac{P_{\mathrm{th}}}{\Delta_\eta+i\kappa_{\mathrm{s}}/2}
\left[\left|g_{\mathrm{CW},i}^{(\eta)}\right|^2\langle\widehat a_{\mathrm{CW}}\rangle
+\bigl(g_{\mathrm{CW},i}^{(\eta)}\bigr)^*g_{\mathrm{CCW},i}^{(\eta)}\langle\widehat a_{\mathrm{CCW}}\rangle\right],
\label{eq:spin-self-energy-cw}\\
-i\sum_{i,\eta}\bigl(g_{\mathrm{CCW},i}^{(\eta)}\bigr)^*\langle\widehat{\sigma}_{i,\eta}^-\rangle
=-i\sum_{i,\eta}\frac{P_{\mathrm{th}}}{\Delta_\eta+i\kappa_{\mathrm{s}}/2}
\left[\bigl(g_{\mathrm{CCW},i}^{(\eta)}\bigr)^*g_{\mathrm{CW},i}^{(\eta)}\langle\widehat a_{\mathrm{CW}}\rangle
+\left|g_{\mathrm{CCW},i}^{(\eta)}\right|^2\langle\widehat a_{\mathrm{CCW}}\rangle\right].
\label{eq:spin-self-energy-ccw}
\end{gather}
\end{subequations}
\endgroup
Thus, the collective spin-photon coupling strength for cavity mode $\alpha$ and transition $\eta$ is\cite{SI:Diniz2011}
\begin{gather}
g_{\alpha}^{(\eta)}=\sqrt{\sum_iP_{\mathrm{th}}\left|g_{\alpha i}^{(\eta)}\right|^2}.
\label{eq:collective-coupling-sum}
\end{gather}
For a spatially uniform \Cr{} density $\rho$, replacing the discrete sum by $\sum_i\rightarrow\rho\int_{\mathrm{ruby}}\mathrm{d}V$ gives, with $\rho_{\mathrm{pol}}=P_{\mathrm{th}}\rho$:
\begin{gather}
\begin{aligned}
g_{\alpha}^{(+1)}&=\frac{g_{\perp}\mu_{\mathrm B}M}{2\hbar}
\sqrt{\rho_{\mathrm{pol}}\int_{\mathrm{ruby}}\left|B_{\alpha,R}^{\mathrm{zpf}}(\mathbf r)\right|^2\,\mathrm dV},\\
g_{\alpha}^{(-1)}&=\frac{g_{\perp}\mu_{\mathrm B}M}{2\hbar}
\sqrt{\rho_{\mathrm{pol}}\int_{\mathrm{ruby}}\left|B_{\alpha,L}^{\mathrm{zpf}}(\mathbf r)\right|^2\,\mathrm dV}.
\end{aligned}
\label{eq:collective-coupling-integral}
\end{gather}
\par\nointerlineskip\indent In the axisymmetric COMSOL model, the RCP and LCP components are evaluated as $B_r-iB_{\phi}$ and $B_r+iB_{\phi}$, respectively, up to phase factors of unit modulus. Since quantisation changes only the field normalisation, the circular-polarisation fractions $F_R^{(\alpha)}$ and $F_L^{(\alpha)}$ obtained from the classical eigenfields are unchanged for the zero-point field.

The bare CW and CCW modes have the same total transverse-field intensity, allowing a common collective-coupling scale $g_0$ to be defined as
\begin{equation}
g_0=\frac{g_{\perp}\mu_{\mathrm B}M}{2\hbar}
\sqrt{\rho_{\mathrm{pol}}\int_{\mathrm{ruby}}
\left(\left|B_{\alpha,R}^{\mathrm{zpf}}\right|^2+\left|B_{\alpha,L}^{\mathrm{zpf}}\right|^2\right)\,\mathrm{d}V}.
\label{eq:common-coupling-scale}
\end{equation}
\par\nointerlineskip\indent The absolute scale $g_0$ is obtained from the experimental fit, while the simulated eigenfields determine only the normalised circular-polarisation fractions and hence the relative CW/CCW coupling strengths. The collective couplings are therefore
\begin{gather}
g_{\alpha}^{(+1)}=g_0\sqrt{F_R^{(\alpha)}},
\qquad
g_{\alpha}^{(-1)}=g_0\sqrt{F_L^{(\alpha)}}.
\label{eq:coupling-from-fractions}
\end{gather}
\par\nointerlineskip\indent The simulated circular-polarisation fractions are $F_R^{(\mathrm{CCW})}=\text{0.55}$, $F_L^{(\mathrm{CCW})}=\text{0.45}$, $F_R^{(\mathrm{CW})}=\text{0.45}$, and $F_L^{(\mathrm{CW})}=\text{0.55}$. Thus, for the $\Delta m_{\mathrm{s}}=+1$ transition,
\begin{gather}
g_{\mathrm{CCW}}^{(+1)}=g_0\sqrt{F_R^{(\mathrm{CCW})}}\equiv g_{\mathrm{d}},
\qquad
g_{\mathrm{CW}}^{(+1)}=g_0\sqrt{F_R^{(\mathrm{CW})}}\equiv g_{\mathrm{m}}.
\label{eq:dominant-minor-couplings}
\end{gather}
\par\begingroup
\rightskip=0pt plus 1.5em
\noindent For the $\Delta m_{\mathrm{s}}=-1$ transition,
\begin{gather}
g_{\mathrm{CW}}^{(-1)}=g_0\sqrt{F_L^{(\mathrm{CW})}}\equiv g_{\mathrm{d}},
\qquad
g_{\mathrm{CCW}}^{(-1)}=g_0\sqrt{F_L^{(\mathrm{CCW})}}\equiv g_{\mathrm{m}}.
\label{eq:minor-dominant-lcp}
\end{gather}
\par\endgroup
The simulated polarisation fractions therefore fix the dominant-to-minor coupling ratio as
\begin{equation}
\frac{g_{\mathrm{d}}}{g_{\mathrm{m}}}
=\sqrt{\frac{F_R^{(\mathrm{CCW})}}{F_R^{(\mathrm{CW})}}}
=\sqrt{\frac{F_L^{(\mathrm{CW})}}{F_L^{(\mathrm{CCW})}}}
\approx1.1.
\label{eq:coupling-ratio}
\end{equation}

\subsection*{Two-mode cavity response and transmission}

The cross terms in Eqs.~\eqref{eq:spin-self-energy-cw} and \eqref{eq:spin-self-energy-ccw} describe spin-mediated coupling between the CW and CCW modes. Under the phase convention used in Methods, the CW and CCW single-spin-photon coupling coefficients have opposite azimuthal phase dependences, $g_{\mathrm{CW},i}^{(\eta)}\propto e^{-im\phi_i}$ and $g_{\mathrm{CCW},i}^{(\eta)}\propto e^{+im\phi_i}$, so that for an azimuthally uniform spin ensemble,\cite{SI:Sun2011}
\begin{gather}
\begin{aligned}
\sum_i P_{\mathrm{th}}\bigl(g_{\mathrm{CW},i}^{(\eta)}\bigr)^*g_{\mathrm{CCW},i}^{(\eta)}
&\propto\int_0^{2\pi} e^{+2im\phi}\,\mathrm d\phi=0,\\
\sum_i P_{\mathrm{th}}\bigl(g_{\mathrm{CCW},i}^{(\eta)}\bigr)^*g_{\mathrm{CW},i}^{(\eta)}
&\propto\int_0^{2\pi} e^{-2im\phi}\,\mathrm d\phi=0.
\end{aligned}
\label{eq:azimuthal-phase-winding}
\end{gather}
\par\nointerlineskip\indent Under this condition, substituting Eqs.~\eqref{eq:spin-self-energy-cw} and \eqref{eq:spin-self-energy-ccw} into Eq.~(3) gives
\begin{align}
\frac{\mathrm{d}\langle a_{\mathrm{CW}}\rangle}{\mathrm{d}t}
&=iD_{\mathrm{CW}}\langle a_{\mathrm{CW}}\rangle-iJ\langle a_{\mathrm{CCW}}\rangle
+\sum_{j=1}^{2}\sqrt{\kappa_j}\,e^{-im\phi_j}s_{j,\mathrm{in}},
\label{eq:reduced-cw-response}\\
\frac{\mathrm{d}\langle a_{\mathrm{CCW}}\rangle}{\mathrm{d}t}
&=iD_{\mathrm{CCW}}\langle a_{\mathrm{CCW}}\rangle-iJ\langle a_{\mathrm{CW}}\rangle
+\sum_{j=1}^{2}\sqrt{\kappa_j}\,e^{+im\phi_j}s_{j,\mathrm{in}},
\label{eq:reduced-ccw-response}
\end{align}
where
\begin{gather}
D_\alpha=\Delta_{\mathrm c}+i\frac{\kappa_{\mathrm c}}{2}
-\sum_{\eta=\pm1}\frac{\bigl(g_{\alpha}^{(\eta)}\bigr)^2}{\Delta_\eta+i\kappa_{\mathrm{s}}/2}.
\label{eq:dressed-detuning}
\end{gather}
\par\nointerlineskip\indent For excitation through port 1 only, $s_{2,\mathrm{in}}=0$. The steady-state solutions of Eqs.~\eqref{eq:reduced-cw-response} and \eqref{eq:reduced-ccw-response} are
\begin{align}
\langle a_{\mathrm{CW}}\rangle
&=\frac{i\sqrt{\kappa_1}\left(D_{\mathrm{CCW}}e^{-im\phi_1}+Je^{+im\phi_1}\right)}
{D_{\mathrm{CW}}D_{\mathrm{CCW}}-J^2}\,s_{1,\mathrm{in}},
\label{eq:port-one-cw-field}\\
\langle a_{\mathrm{CCW}}\rangle
&=\frac{i\sqrt{\kappa_1}\left(Je^{-im\phi_1}+D_{\mathrm{CW}}e^{+im\phi_1}\right)}
{D_{\mathrm{CW}}D_{\mathrm{CCW}}-J^2}\,s_{1,\mathrm{in}}.
\label{eq:port-one-ccw-field}
\end{align}
\par\nointerlineskip\indent Substituting Eqs.~\eqref{eq:port-one-cw-field} and \eqref{eq:port-one-ccw-field} into the input--output relation in Eq.~(5) and adding the reciprocal background $S_{\mathrm{bg}}$ gives $S_{21}$ in Eq.~(6). Repeating the same procedure for excitation through port 2 gives $S_{12}$ in Eq.~(7).

Magnetic-field reversal interchanges the two transition frequencies but leaves the couplings in Eqs.~\eqref{eq:dominant-minor-couplings} and \eqref{eq:minor-dominant-lcp} unchanged, giving
\begin{equation}
D_{\mathrm{CW}}(\omega,-B)=D_{\mathrm{CCW}}(\omega,+B),
\qquad
D_{\mathrm{CCW}}(\omega,-B)=D_{\mathrm{CW}}(\omega,+B).
\label{eq:field-reversal-detunings}
\end{equation}
Using Eqs.~(6) and (7) of Methods then gives
\begin{equation}
S_{21}(\omega,+B)=S_{12}(\omega,-B),
\qquad
S_{12}(\omega,+B)=S_{21}(\omega,-B).
\label{eq:field-reversal-symmetry}
\end{equation}
This field-reversal symmetry is consistent with the four measured transmission maps.

\subsection*{Fitting parameters}

The adopted values and their determination are summarised below.
\begin{table}[!htbp]
\centering
\caption{Parameters used in the fit.}
\label{tab:fitting-parameters}
\linespread{1.00}\small
\renewcommand{\arraystretch}{1.08}
\setlength{\tabcolsep}{3pt}
\begin{tabular*}{\linewidth}{@{\extracolsep{\fill}}>{\raggedright\arraybackslash}p{0.245\linewidth}l l >{\raggedright\arraybackslash}p{0.26\linewidth}@{}}
\toprule
Parameter & Symbol & Value & Determination \\
\midrule
Azimuthal mode number & $m$ & 17 & Fixed by the $\mathrm{WGH}_{17,0,0}$ mode assignment (Section~S3) \\
Bare cavity frequency & $\omega_{\mathrm{c}}/2\pi$ & \mbox{$11.51020$}$\,\mathrm{GHz}$ & Fitted near the measured cavity resonance \\
Loaded quality factor & $Q_{\mathrm{L}}$ & \mbox{$78{,}000$} & Fixed (Fig.~1d) \\
Loaded cavity linewidth & $\kappa_{\mathrm{c}}/2\pi$ & \mbox{$147$}$\,\mathrm{kHz}$ & Derived from $(\omega_{\mathrm{c}}/2\pi)/Q_{\mathrm{L}}$ \\
Zero-field spin frequency & $\omega_0/2\pi$ & $11.49\,\mathrm{GHz}$ & Fixed (Section~S2) \\
Axial gyromagnetic ratio & $\gamma_{\mathrm{e}}/2\pi$ & $28\,\mathrm{GHz\,T^{-1}}$ & Fixed (Section~S2) \\
Spin linewidth & $\kappa_{\mathrm{s}}/2\pi$ & $56\,\mathrm{MHz}$ & Fixed from the measured EPR linewidth (Section~S2) \\
\midrule
Common collective-coupling scale & $g_0/2\pi$ & $6.4\,\mathrm{MHz}$ & Fitted \\
Dominant collective coupling & $g_{\mathrm{d}}/2\pi$ & $4.8\,\mathrm{MHz}$ & Derived from $g_0$ and the simulated circular-polarisation fractions (Eq.~\eqref{eq:dominant-minor-couplings}) \\
Minor collective coupling & $g_{\mathrm{m}}/2\pi$ & $4.3\,\mathrm{MHz}$ & Derived from $g_0$ and the simulated circular-polarisation fractions (Eq.~\eqref{eq:dominant-minor-couplings}) \\
Coherent backscattering rate & $J/2\pi$ & $20\,\mathrm{kHz}$ & Fitted \\
Effective azimuth, port~1 & $\phi_1$ & $-2.3^\circ$ & Fitted \\
Effective azimuth, port~2 & $\phi_2$ & $+2.3^\circ$ & Fitted \\
\midrule
Geometric mean of port coupling rates & $\sqrt{\kappa_1\kappa_2}/2\pi$ & $9\,\mathrm{kHz}$ & Fitted \\
Reciprocal background transmission & $S_{\mathrm{bg}}$ & \mbox{$0.035$}$e^{\mathrm{i}33.3^{\circ}}$ & Fitted \\
\bottomrule
\end{tabular*}
\end{table}
\FloatBarrier
\endgroup

\section{S5. Comparison of calculated and fitted cooperativities}
\label{sec:cooperativity-comparison}

For a cavity mode with an angular frequency $\omega_c$ and a magnetic mode volume $V_{\mathrm{WGM}}$, the theoretical single-spin-photon coupling strength can be calculated using\cite{SI:Wilcox2022}
\begin{equation}
g_s=\frac{\gamma_e n_{\perp}}{2}\sqrt{\frac{\hbar\omega_c\mu_0}{V_{\mathrm{WGM}}}}.
\label{eq:single-spin-rate}
\end{equation}
Here, $\mu_0$ is the vacuum permeability, $\gamma_e=g_e\mu_B/\hbar$ is the electron gyromagnetic ratio, and $n_{\perp}$ is the transverse-field geometric factor. Because the microwave magnetic field of the $\mathrm{WGH}_{17,0,0}$ mode is predominantly transverse to the spin-quantisation axis that can drive the transitions, $n_{\perp}=1$ is used. The number of thermally polarised spins participating in the coupling is $N_{\mathrm{pol}}=\rho_{\mathrm{pol}}\zeta V_{\mathrm{WGM}}$, where $\rho_{\mathrm{pol}}$ is the polarised spin density and $\zeta$ is the magnetic filling factor. The collective coupling strength is therefore $g_{\mathrm{eff}}=g_s\sqrt{N_{\mathrm{pol}}}$. Using the measured cavity linewidth $\kappa_c/2\pi=$\,\mbox{$147$}$\,\mathrm{kHz}$, the theoretical cooperativity is given by
\begin{equation}
C_{\mathrm{th}}=\frac{4g_{\mathrm{eff}}^2}{\kappa_s\kappa_c}
=\frac{\gamma_e^2 n_{\perp}^2\hbar\mu_0\rho_{\mathrm{pol}}Q_L\zeta}{\kappa_s}.
\label{eq:theoretical-cooperativity}
\end{equation}
\par\nointerlineskip\indent For this estimate, we approximate the transverse gyromagnetic ratio by the axial value $\gamma_e/2\pi\approx28\,\mathrm{GHz\,T^{-1}}$ (Section~S2). Substituting the independently determined material and cavity parameters, including the unrounded values of $\rho_{\mathrm{pol}}$ and $\gamma_e$ from Sections~S1 and S2, respectively, and $\kappa_s/2\pi=56\,\mathrm{MHz}$, gives $C_{\mathrm{th}}=\text{26.9}$. For the fit-derived cooperativity, we combine $g_d/2\pi=\text{4.8}\,\mathrm{MHz}$ and $g_m/2\pi=\text{4.3}\,\mathrm{MHz}$ with the same cavity linewidth used for $C_{\mathrm{th}}$. The relation $C_{d,m}=4g_{d,m}^2/(\kappa_s\kappa_c)$, evaluated with the unrounded coupling strengths, then gives $C_d=11.0$ and $C_m=9.0$, respectively. Their sum, $C_{\mathrm{fit}}=C_d+C_m=20$, is comparable to $C_{\mathrm{th}}$.

Despite the cooperativities exceeding unity, the system does not exhibit a resolved normal-mode splitting because the spin linewidth is much broader than the coupling strengths. With the linewidth convention used here, resolved normal-mode splitting requires\cite{SI:BittonHaran2022}
\begin{equation}
g_{d,m}>\frac{\kappa_s+\kappa_c}{4}\simeq2\pi\times\text{14}\,\mathrm{MHz},
\label{eq:normal-mode-separation}
\end{equation}
which is larger than both fitted coupling strengths. The system therefore operates in a high-cooperativity, linewidth-unresolved collective-coupling regime. In this regime, the broad spin susceptibility produces strong absorptive and dispersive modifications of the narrow WGM response, giving rise to the $Q$-spoiled regime and, together with the chiral coupling asymmetry, the observed direction-dependent microwave transmission.

\section{S6. Optimisation of the magnetometer operating conditions}
\label{sec:magnetometer-optimisation}

As described in the main text, the operating frequency and bias field of the dip configuration were first determined from a two-dimensional map of the magnetometer output as a function of magnetic field and driving frequency. The peak configuration was optimised using the same procedure. The input microwave power was then optimised for both configurations. Together, these parameters define the operating conditions used in the magnetometry measurements.

\begin{figure}[t]
  \centering
  \includegraphics[width=1.0\linewidth]{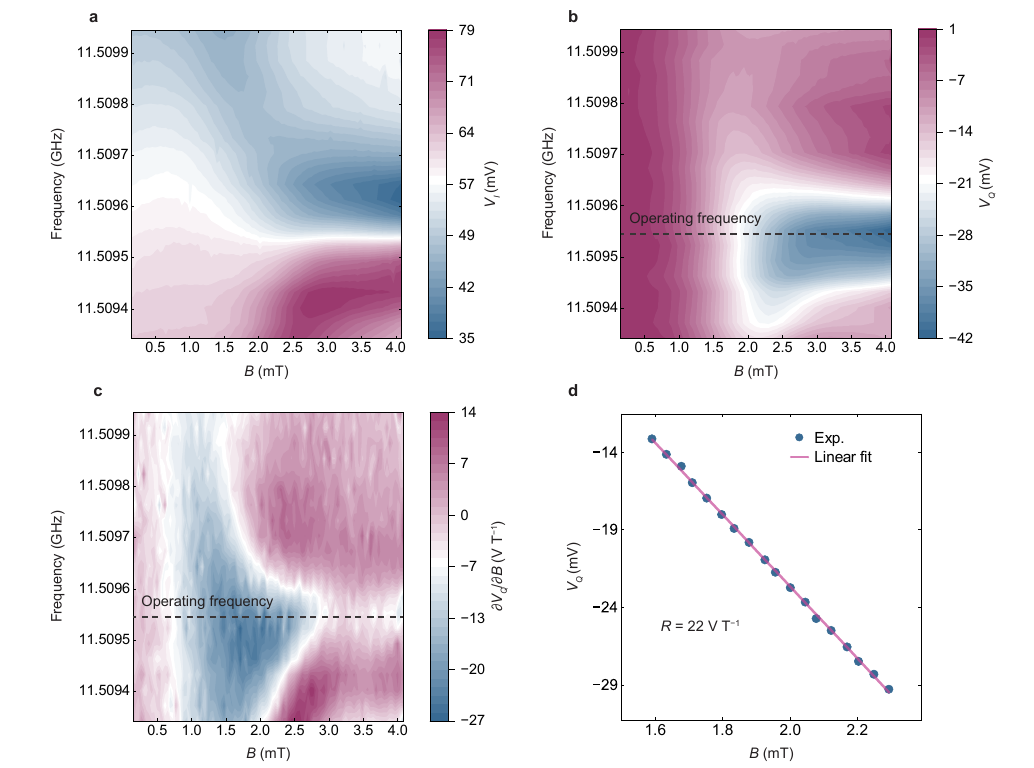}
  \caption{\textbf{Optimisation of the peak-configuration operating point.} \textbf{a,b}, Simultaneously measured in-phase ($V_I$) and quadrature ($V_Q$) responses as functions of magnetic field and driving frequency at $P_{\mathrm{in}}=0\,\mathrm{dBm}$. The dashed line indicates the selected operating frequency of \mbox{$11.50955$}$\,\mathrm{GHz}$. \textbf{c}, Corresponding field-derivative map calculated from the quadrature response, $\partial V_Q/\partial B$. \textbf{d}, Field-dependent $V_Q$ response at the selected operating point with a linear fit, yielding a responsivity of approximately \mbox{$22$}$\,\mathrm{V\,T^{-1}}$.}
  \label{fig:peak-operating-point}
\end{figure}
\FloatBarrier

At an input microwave power of $0\,\mathrm{dBm}$, the in-phase and quadrature output voltages, $V_I$ and $V_Q$, were recorded simultaneously while sweeping the magnetic field and driving frequency using the sweep parameters described in Methods (Fig.~\ref{fig:peak-operating-point}a,b). At each driving frequency, the field derivatives $\partial V_I/\partial B$ and $\partial V_Q/\partial B$, i.e., the responsivities, were calculated. The operating point was then selected by comparing the magnitudes of these responsivities within locally linear regions. The maximum responsivity was obtained from $V_Q$ at \mbox{$11.50955$}$\,\mathrm{GHz}$. Accordingly, $V_Q$ was selected as the peak-configuration magnetometer output, with an operating frequency of \mbox{$11.50955$}$\,\mathrm{GHz}$ and a corresponding bias field of approximately $1.9\,\mathrm{mT}$ (Fig.~\ref{fig:peak-operating-point}c). The $V_Q(B)$ response at this operating point is approximately linear over the selected field interval, yielding a responsivity of approximately \mbox{$22$}$\,\mathrm{V\,T^{-1}}$ from a linear fit (Fig.~\ref{fig:peak-operating-point}d). The responsivity obtained in this operating-point scan differs slightly from that obtained in the subsequent power-dependence measurement because the two values were extracted from independent magnetic-field sweeps.

With the operating frequency and bias field determined for the peak and dip configurations, the input microwave power was subsequently optimised by evaluating the resulting magnetic-field sensitivity.

For each configuration $j$ ($j=\mathrm{peak}$ or $\mathrm{dip}$), the input microwave power $P_{\mathrm{in}}$ was varied from 0 to $24\,\mathrm{dBm}$ in $3\,\mathrm{dB}$ increments while the driving frequency was fixed at the corresponding operating frequency. At each power level, the magnetic field was swept around the operating point, and the responsivity was obtained as
\[
R_j(P_{\mathrm{in}})=\left|\frac{\mathrm{d}V_j}{\mathrm{d}B}\right|,
\]
where $R_j(P_{\mathrm{in}})$ was extracted from a linear fit to the locally linear region of the corresponding voltage response $V_j(B)$.

At each input power, the output-voltage noise spectra were measured both on and off resonance. The projected magnetic-field sensitivity was calculated from the off-resonance voltage noise and the responsivity measured at the same input power:
\[
S_{B,\mathrm{proj},j}^{1/2}(f,P_{\mathrm{in}})=\frac{S_{V,\text{off-res},j}^{1/2}(f,P_{\mathrm{in}})}{R_j(P_{\mathrm{in}})}.
\]
\par\nointerlineskip\indent Fig.~\ref{fig:power-dependent-sensitivity} shows the magnetic-field sensitivity spectra of the peak and dip configurations at different input powers. The representative sensitivity at each input power was defined as the median value within the 20--$\text{29.3}\,\mathrm{kHz}$ frequency band\cite{SI:Barry2024}:
\[
\text{$\mathcal{S}_{\mathrm{med},j}$}(P_{\mathrm{in}})
=\underset{20\,\mathrm{kHz}\leq f\leq\text{29.3}\,\mathrm{kHz}}{\operatorname{median}}
\left[S_{B,\mathrm{proj},j}^{1/2}(f,P_{\mathrm{in}})\right].
\]
\par\nointerlineskip\indent The optimal input power was determined by minimising this median sensitivity. Within the investigated power range, both configurations reached their minimum median sensitivity at $P_{\mathrm{in}}=24\,\mathrm{dBm}$, corresponding to approximately $575\,\mathrm{pT\,Hz^{-1/2}}$ for the peak configuration and $324\,\mathrm{pT\,Hz^{-1/2}}$ for the dip configuration. Therefore, $P_{\mathrm{in}}=24\,\mathrm{dBm}$ was selected for subsequent magnetometry measurements.

\begin{figure}[t]
  \centering
  \includegraphics[width=1.0\linewidth]{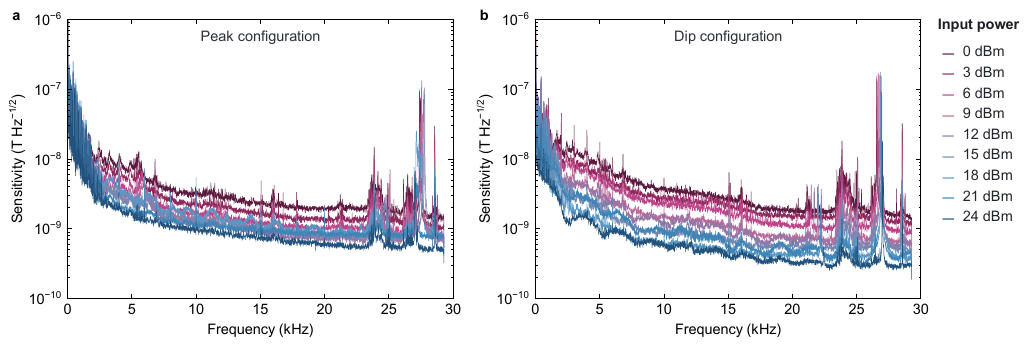}
  \caption{\textbf{Projected magnetic-field sensitivity versus input microwave power.} \textbf{a,b,} Projected sensitivity spectra for the peak (\textbf{a}) and dip (\textbf{b}) configurations at input powers from 0 to $24\,\mathrm{dBm}$ in $3\,\mathrm{dB}$ increments.}
  \label{fig:power-dependent-sensitivity}
\end{figure}
\FloatBarrier

\section{S7. Microwave-source optimisation and Johnson--Nyquist noise limit}
\label{sec:microwave-source-noise}

The noise introduced by the microwave source was evaluated by comparing an E8257D PSG (Keysight) with a SynthHD Pro (Windfreak Technologies). The output-voltage noise amplitude spectral densities were measured from the magnetometer readout chain, providing an \textit{in situ} comparison of the source-associated readout noise rather than a separated measurement of the single-sideband phase noise.

As shown in Fig.~\ref{fig:microwave-source-noise}, the E8257D source exhibited lower voltage noise below approximately $6\,\mathrm{MHz}$, covering the frequency range relevant to the magnetometry measurements. It was therefore used as the microwave source for subsequent sensitivity measurements.

\begin{figure}[t]
  \centering
  \includegraphics[width=110mm]{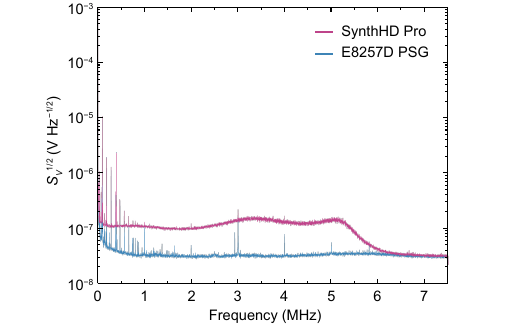}
  \caption{\textbf{\textit{In situ} comparison of microwave-source-dependent readout noise.} Output-voltage noise amplitude spectral densities measured using the E8257D PSG (blue line) and SynthHD Pro (magenta line) under otherwise identical readout conditions.}
  \label{fig:microwave-source-noise}
\end{figure}

After optimising the microwave source and readout conditions, the measured sensitivity was compared with the fundamental thermal noise limit imposed by Johnson--Nyquist noise. This limit provides a benchmark for the sensitivity attainable with the present readout configuration.

For a matched $50\,\Omega$ input at temperature $T$, the Johnson--Nyquist-noise-limited magnetic-field sensitivity can be estimated as\cite{SI:Wilcox2022}
\[
S_{B,\mathrm{JN},j}^{1/2}
=\frac{G\sqrt{k_{\mathrm B}TZ_0}}{FR_j},
\]
where $G$ is the effective RF-to-baseband voltage gain, $Z_0=50\,\Omega$ is the termination impedance, $F=\sqrt{2}$ accounts for the single-quadrature IQ readout, and $R_j=|\mathrm{d}V_j/\mathrm{d}B|$ is the measured responsivity for configuration $j$.

Using \mbox{$G\approx11.2$} ($21\,\mathrm{dB}$), $T=\text{293}\,\mathrm{K}$, and the optimised responsivities $R_{\mathrm{peak}}=92\,\mathrm{V\,T^{-1}}$ and $R_{\mathrm{dip}}=292\,\mathrm{V\,T^{-1}}$, the corresponding Johnson--Nyquist-noise-limited sensitivities are calculated to be $\text{38.8}\,\mathrm{pT\,Hz^{-1/2}}$ and $\text{12.2}\,\mathrm{pT\,Hz^{-1/2}}$ for the peak and dip configurations, respectively. These values represent the thermal-noise-limited sensitivity bounds of the two configurations.

\section{S8. Calibration and control measurements for broadband magnetic sensing}
\label{sec:zero-bias-moving-target}

The moving-target measurements in Fig.~4 were performed without an externally applied bias field. The measurements below establish the responsivity calibration and provide the control experiments used to identify the moving-target response.

Following the same procedure described above for selecting the maximum-slope operating point, we determined the maximum zero-bias responsivity to be $38.8\,\mathrm{V\,T^{-1}}$, as shown in Fig.~\ref{fig:zero-bias-controls}a.

To assess whether the detected moving-target response is dominated by magnetic-field modulation rather than direct mechanical vibration or electronic pickup, we compared measurements acquired under resonant and off-resonant conditions. As shown in Fig.~\ref{fig:zero-bias-controls}b, the passage of the target produces a pronounced voltage signal under the resonant condition, whereas the corresponding response is strongly suppressed under the off-resonant condition. This marked reduction is consistent with the detected response arising predominantly from magnetic-field modulation through the resonant magnetometer response.

The spatial dependence was examined by placing the ruby magnetometer at three positions relative to the circular track while keeping the motor and acquisition settings unchanged (Fig.~\ref{fig:zero-bias-controls}c). Position 1 was directly beneath the track, Position 2 was below the side of the track, and Position 3 was at the centre of the circular track, corresponding to progressively larger minimum separations between the moving target and the magnetometer. The detected signal amplitude decreases successively from Position 1 to Position 3, consistent with the reduction in the target-induced magnetic field with increasing separation. This spatial dependence demonstrates that the magnetometer is sensitive to the relative proximity of the moving target and can distinguish different target proximities through the detected magnetic-signal amplitude.

Fig.~\ref{fig:zero-bias-controls}d compares the frequency-domain spectra in the $450$--$650\,\mathrm{Hz}$ range for motors operated at $17{,}800$, $21{,}200$, and $24{,}500\,\mathrm{r\,min^{-1}}$ with the stationary noise floor. At all three motor speeds, a similarly shaped peak centred near $550\,\mathrm{Hz}$ is observed above the noise floor. Its nearly unchanged frequency with motor speed distinguishes it from the motion- and rotation-related components $f_{\mathrm{M}}$ and $f_{\mathrm{R}}$, and supports its assignment to the vibration-related component $f_{\mathrm{V}}$ discussed in the main text.

\begin{figure}[t]
  \centering
  \includegraphics[width=1.0\linewidth]{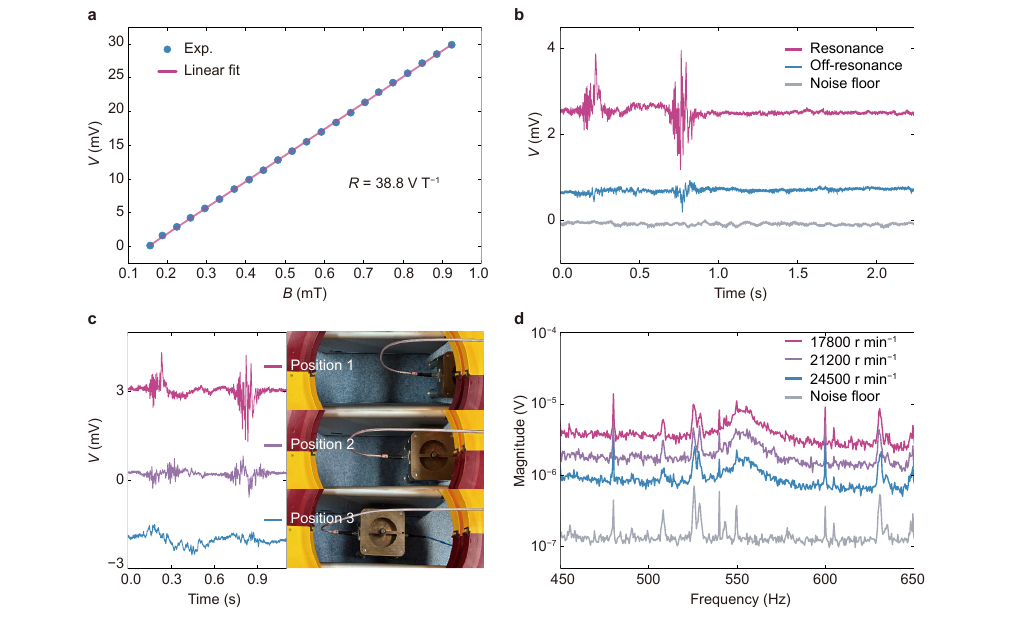}
  \caption{\textbf{Zero-bias calibration and control measurements for moving-target sensing.} \textbf{a}, Magnetometer output voltage as a function of the applied calibration field. The linear fit gives a responsivity of $38.8\,\mathrm{V\,T^{-1}}$. \textbf{b}, Time-domain responses measured under resonant and off-resonant conditions, together with the stationary noise trace. \textbf{c}, Time-domain responses obtained with the ruby magnetometer at three positions relative to the circular track. The photographs show the corresponding sensor locations. \textbf{d}, Frequency-domain spectra in the $450$--$650\,\mathrm{Hz}$ range for motor speeds of $17{,}800$, $21{,}200$, and $24{,}500\,\mathrm{r\,min^{-1}}$, together with the stationary noise floor. For clarity, the data in b--d are vertically offset from one another.}
  \label{fig:zero-bias-controls}
\end{figure}
\FloatBarrier

\section{S9. Calibration of the Helmholtz-coil magnetic field}
\label{sec:helmholtz-calibration}

The magnetic field was generated using a home-built Helmholtz coil consisting of two $500$-mm-diameter coils with $450$ turns each and a copper-wire diameter of $1.5\,\mathrm{mm}$. The coil provides a maximum magnetic field of approximately $10\,\mathrm{mT}$ at $5\,\mathrm{A}$.

During the measurements, a Hall probe was positioned horizontally adjacent to the copper cavity at the same vertical level as the centre of the ruby crystal, such that it measured the axial magnetic-field component $B_z$. After completion of the experiments, the cavity was removed and the Hall probe was mounted on a three-axis translation stage for spatial calibration. Because the $\mathrm{WGH}_{17,0,0}$ mode is predominantly confined to the circumferential region of the ruby crystal, $B_z$ was measured at eight azimuthal positions along the ruby circumference, separated by $45^\circ$ (Fig.~\ref{fig:magnetic-field-calibration}). The measurements give a mean field of $\overline{B}=$\,\mbox{$2.540$}$\,\mathrm{mT}$ and a standard deviation of $\sigma_B=$\,\mbox{$0.005$}$\,\mathrm{mT}$. The relative spatial variation, defined as $\sigma_B/\overline{B}\times100\%$, is approximately \mbox{$0.2\%$}, confirming the uniformity of the applied magnetic field over the WGM mode region.

\begin{figure}[t]
  \centering
  \includegraphics[width=110mm]{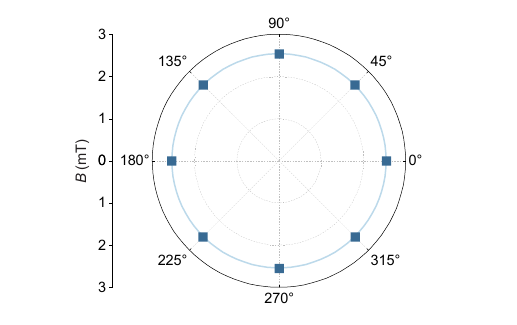}
  \caption{\textbf{Magnetic-field calibration.} In the polar plot, the radial coordinate represents the magnetic-field magnitude and the angular coordinate represents positions around the ruby circumference. The blue squares show the measured field at eight angular positions, and the blue circular line indicates the mean field, \mbox{$2.540$}$\,\mathrm{mT}$.}
  \label{fig:magnetic-field-calibration}
\end{figure}
\FloatBarrier

At the Hall-probe position used during the experiments, the measured field was \mbox{$2.496$}$\,\mathrm{mT}$, corresponding to an offset of \mbox{$0.044$}$\,\mathrm{mT}$ relative to the mean field at the ruby position. All reported magnetic-field values were therefore corrected by adding this constant offset.

\renewcommand{\refname}{Supplementary References}
\begingroup
\renewcommand{\baselinestretch}{1.1}\selectfont

\endgroup

\endgroup

\end{document}